\documentclass[letterpaper]{article} % DO NOT CHANGE THIS
\usepackage[preprint]{aaai2027}  % DO NOT CHANGE THIS
\usepackage[hyphens]{url}  % DO NOT CHANGE THIS
\usepackage{graphicx} % DO NOT CHANGE THIS
\usepackage{natbib}  % DO NOT CHANGE THIS AND DO NOT ADD ANY OPTIONS TO IT
\usepackage{caption} % DO NOT CHANGE THIS AND DO NOT ADD ANY OPTIONS TO IT
\usepackage{algorithm}
\usepackage{algorithmic}

\usepackage{newfloat}
\usepackage{listings}
\DeclareCaptionStyle{ruled}{labelfont=normalfont,labelsep=colon,strut=off} % DO NOT CHANGE THIS
\floatstyle{ruled}
\newfloat{listing}{tb}{lst}{}
\floatname{listing}{Listing}

\usepackage{booktabs}

\title{Mapping the Succinctness of Non-Monotone Probabilistic Circuits}
\author{
    Jonas R. L. Gon\c{c}alves,
    Pedro Zuidberg Dos M\'artires
}
\affiliations{
    Örebro University, Sweden 
}

\usepackage{amsmath, amssymb, mathtools, amsfonts}
\usepackage{amsthm}
\usepackage{nicefrac}

\usepackage[dvipsnames]{xcolor} 
\usepackage{tikz,pgf}
\usetikzlibrary{trees, positioning, arrows.meta, calc, shapes.arrows}
\usetikzlibrary{shapes.geometric, positioning, decorations.markings}
\usetikzlibrary{decorations.pathreplacing,calligraphy,calc,hobby,intersections,through}
\usetikzlibrary{spn}
\pgfplotsset{compat=1.18}

\usepackage[most]{tcolorbox}

\usepackage{subcaption}
\usepackage{booktabs}

\usepackage{xspace}
\usepackage{dirtytalk}
\usepackage{footmisc}
\usepackage{textgreek}
\usepackage{dsfont}
\usepackage{thm-restate}
\usepackage{thmtools} % for qeds

\usepackage{microtype}
\usepackage{silence}
\usepackage[inline]{enumitem}

\definecolor{oiOrange}{HTML}{E69F00}
\definecolor{oiSkyBlue}{HTML}{56B4E9}
\definecolor{oiGreen}{HTML}{009E73}
\definecolor{oiYellow}{HTML}{F0E442}
\definecolor{oiBlue}{HTML}{0072B2}
\definecolor{oiRed}{HTML}{D55E00}
\definecolor{oiPurple}{HTML}{CC79A7}
\definecolor{oiBlack}{HTML}{000000}
\definecolor{oiGray}{HTML}{A0A0A0}

\newcommand{\cf}{cf.\xspace}

\newcommand{\ie}{i.e.\xspace}

\newcommand{\Prob}{\ensuremath{\mathbb{P}}}

\newcommand{\boolset}{\ensuremath{\{0, 1\}}}    
\newcommand{\C}{\ensuremath{\mathbb{C}}}

\DeclareMathOperator{\vars}{vars}

\DeclareMathOperator{\scope}{scope}
\DeclareMathOperator{\inputs}{in}
\newcommand{\Trace}{\ensuremath{\mathrm{Tr}}}
\newcommand{\Rank}{\ensuremath{\mathrm{Rank}}}
\newcommand{\Root}{\ensuremath{\mathrm{root}}}

\newcommand{\vnodes}{\ensuremath{\mathrm{vnodes}}}
\newcommand{\leaves}{\ensuremath{\mathrm{leaves}}}

\foreach \L in {a,b,c,d,e,f,g,h,i,j,k,l,m,n,o,p,q,r,s,t,u,v,w,x,y,z,%
                A,B,C,D,E,F,G,H,I,J,K,L,M,N,O,P,Q,R,S,T,U,V,W,X,Y,Z}{%
  \expandafter\xdef\csname\L vars\endcsname{\noexpand\ensuremath{\noexpand\mathbf{\L}}}%
}
\foreach \L in {a,b,c,d,e,f,g,h,i,j,k,l,m,n,o,p,q,r,s,t,u,v,w,x,y,z,%
                A,B,C,D,E,F,G,H,I,J,K,L,M,N,O,P,Q,R,S,T,U,V,W,X,Y,Z}{%
  \expandafter\xdef\csname\L var\endcsname{\noexpand\ensuremath{\noexpand{\L}}}%
}

\newcommand{\numvar}{N}
\newcommand{\weight}{\ensuremath{w}}
\newcommand{\qop}{\ensuremath{\Phi}}

\newcommand{\identity}{\ensuremath{\mathds{1}}}
\newenvironment{talign}
{\align}
{\endalign}

\newcommand{\itree}{\mathcal I}
\newcommand{\jtree}{\mathcal J}

\newcommand{\itreeset}{\mathcal S}

\newcommand{\comatrix}{\mathcal M}

\newcommand{\alphavec}{ \boldsymbol{\alpha}}
\newcommand{\betavec}{ \boldsymbol{\beta}}

\DeclareMathOperator{\osdim}{\dim_{\textrm{vos}}}

\newcommand{\udisjgn}{{\mathrm{UDISJ_{G_n}}}}
\newcommand{\cbsn}{{\ensuremath{\mathrm{CBS_n}}}}
\newcommand{\pcbsn}{\Prob_{\mathrm{CBS_n}}}

\newcommand{\poly}{\mathrm{poly}}

\newcommand{\cc}[1]{\ensuremath{\text{\sffamily #1}}\xspace}

\newcommand{\pcs}{\cc{PCs}}
\newcommand{\dpc}{\cc{D-PC}}
\newcommand{\dpcs}{\cc{D-PCs}}
\newcommand{\sdpc}{\cc{SD-PC}}
\newcommand{\sdpcs}{\cc{SD-PCs}}

\newcommand{\punc}{\cc{PUnC}}
\newcommand{\puncs}{\cc{PUnCs}}

\newcommand{\diagpuncs}{\cc{diagonal PUnCs}}

\newcommand{\dpunc}{\cc{D-PUnC}}
\newcommand{\dpuncs}{\cc{D-PUnCs}}
\newcommand{\diagdpunc}{\cc{diagonal D-PUnC}}
\newcommand{\diagdpuncs}{\cc{diagonal D-PUnCs}}

\newcommand{\sdpunc}{\cc{SD-PUnC}}
\newcommand{\sdpuncs}{\cc{SD-PUnCs}}
\newcommand{\diagsdpunc}{\cc{diagonal SD-PUnC}}

\newcommand{\socss}{\cc{SOCSs}}
\newcommand{\msocss}{\cc{\textmu SOCSs}}

\newtcolorbox{quoting}{
    blanker,                  % Removes default backgrounds and borders
    before skip=10pt,         % Space above the quote
    after skip=10pt,          % Space below the quote
    borderline west={3pt}{0pt}{gray!60}, % 3pt thick gray line on the left
    left=12pt,                % Indentation/padding from the left bar
    right=0pt,
}

\declaretheoremstyle[
  spaceabove=3pt,
  spacebelow=3pt,
  headfont=\bfseries,
  bodyfont=\normalfont,
  headpunct={.},
  postheadspace=1em,
  qed=\ensuremath{\lozenge},
]{thmstyle}

\declaretheorem[
  style=thmstyle,
  name=Theorem,
  numberwithin=section
]{theorem}

\declaretheorem[
  style=thmstyle,
  name=Definition,
  sibling=theorem
]{definition}

\declaretheorem[
  style=thmstyle,
  name=Lemma,
  sibling=theorem
]{lemma}

\newenvironment{proofpointer}
  {\begin{proof}[Proof Pointer]}
  {\end{proof}}

\tikzset{
    node/.style={draw, circle, minimum size=1.2cm, inner sep=0pt, thick, anchor=center, align=center},
    inlinenodechar/.style={draw, circle, minimum size=0.36cm, inner sep=0pt, thick, anchor=center}
}

\tikzset{
    sumnode/.style={node, oiOrange, font=\Large, execute at begin node={$\pmb{\boldsymbol{+}}$}},
    prodnode/.style={node, oiSkyBlue, font=\Large, execute at begin node={$\pmb{\boldsymbol{\times}}$}},
    leafnode/.style={node, oiGreen, font=\Large\boldmath} % Pass text inline
}

\tikzset{
    ornode/.style={node, oiOrange, font=\Huge, execute at begin node={$\pmb{\boldsymbol{\lor}}$}},
    andnode/.style={node, oiSkyBlue, font=\Huge, execute at begin node={$\pmb{\boldsymbol{\land}}$}},
    notnode/.style={node, oiPurple, font=\Huge, execute at begin node={$\pmb{\boldsymbol{\neg}}$}},
    litnode/.style={node, oiGreen, font=\Huge\boldmath} % Pass text inline
}

\newcommand{\inlinenode}[2]{\begin{tikzpicture}[baseline=-0.65ex, scale=0.8]
\node[inlinenodechar, #2] {\scriptsize$\boldsymbol{#1}$}; \end{tikzpicture}}

\newcommand{\insum}{\inlinenode{+}{oiOrange}}
\newcommand{\inprod}{\inlinenode{\times}{oiSkyBlue}}
\newcommand{\inleaf}[1][\scriptstyle\bullet]{\inlinenode{#1}{oiGreen}}

\tikzset{
    node_style/.style={
        rectangle,
        draw,
        text centered,
        font=\sffamily\bfseries,
        minimum height=0.6cm,
        minimum width=1.0cm,
        inner sep=4pt
    },
    arrow_style/.style={
        ->,
        >=Stealth,
        shorten >=1pt,
        shorten <=1pt
    },
    dashed_arrow/.style={
        ->,
        >=Stealth,
        dashed,
        shorten >=1pt,
        shorten <=1pt
    }
}

\newcommand{\midlinewidth}{1.0pt}

\newcommand{\middist}{24pt}

\newcommand{\smalldist}{20pt}

\newcommand{\halfdist}{4pt}

\usepackage{lipsum}

\begin{document}

\maketitle

\begin{abstract}
Probabilistic circuits are tractable probabilistic models represented by multilinear arithmetic circuits that compose sums and products, enabling efficient marginalization of arbitrary variable subsets.
Most are monotone: they use only non-negative quantities, which guarantees valid probability distributions but can limit representational succinctness.
Recent work has therefore introduced non-monotone probabilistic circuits that exploit cancellations via negative and complex-valued numbers while preserving tractable inference.
Yet the relative succinctness of these models, both among themselves and compared with classical monotone circuits, remains poorly understood.
We take a step toward a systematic succinctness map for non-monotone probabilistic circuits by studying positive unital circuits (PUnCs), a quantum-information-theoretic framework that encompasses both monotone and non-monotone circuits.
We establish exponential separations between PUnC subclasses and monotone probabilistic circuits.
Our results clarify the emerging landscape of non-monotone probabilistic circuits and lay the foundation for a broadened succinctness map of tractable probabilistic models.
\end{abstract}

\section{Introduction}

A central research direction in knowledge representation is to understand the trade-off between the succinctness of a representation language and the operations it supports efficiently.
\citet{darwiche2002knowledge} formalized this perspective through the knowledge compilation map, which compares Boolean circuit languages by their relative succinctness and their support for polynomial-time queries and transformations.
These languages are distinguished by structural properties such as determinism, smoothness, decomposability, and structured decomposability.
While such properties can make otherwise difficult reasoning tasks tractable, they may also incur an exponential increase in representation size.

This perspective extends naturally from Boolean representations to arithmetic circuits, which replace logical connectives with arithmetic operations.
\citet{de2021compilation} systematically studied subclasses defined by common structural restrictions and derived a succinctness map for monotone arithmetic circuits.
Existing maps, however, remain largely confined to monotone circuits restricted to non-negative parameters.
% A notable exception is \citet{onaka2025and}, who establish succinctness advantages for circuits with signed edges over established monotone Boolean languages.
Classical probabilistic circuits (\dpcs)~\citep{darwiche2000differential,poon2011sum} fit naturally within these arithmetic circuit maps, as their subclasses can be characterized by the same structural properties.

Recent non-monotone probabilistic circuits~\citep{sladek2022encoding,loconte2024subtractive,loconte2025sum,wang2025relationship,zuidberg2025quantum}, however, no longer fit neatly into this picture.
We therefore lack a map explaining when non-monotonicity yields representational advantages, how large these advantages are, and how the resulting classes relate to classical probabilistic circuits.

To address this gap, we use positive unital circuits (\puncs) as a common language for comparing monotone and non-monotone probabilistic circuits.
\puncs lift probabilistic-circuit computations closed over non-negative scalars to computations closed over positive-semidefinite matrices.

\begin{figure}[t]
    \centering
    \begin{tikzpicture}[
        node distance = 1.5cm and 4.0cm,
        node_style/.append style={
            font=\sffamily\bfseries\scriptsize,
            draw=none,
            fill=none,
            inner sep=2pt
        },
        arrow_style/.append style={
            line width=1.2pt
        },
        edge_label/.style={
            font=\sffamily\scriptsize,
            fill=white,
            inner sep=2pt
        }
    ]
        
        % ---------------------------------------------------------
        % Circuit Nodes — Square Formation
        % ---------------------------------------------------------
        \node[node_style] (SDPC) {\sdpc};
        \node[node_style, right=of SDPC] (PC) {\dpc};
        \node[node_style, below=of SDPC] (SDPUnC) {\sdpunc};
        \node[node_style, below=of PC] (PUnC) {\dpunc};
    
        % ---------------------------------------------------------
        % Arrows and Dummy Edge Labels
        % ---------------------------------------------------------
    
        % Literature result
        \draw[arrow_style, oiGreen]
            (SDPC) --
            node[edge_label, midway, above, above=5pt] {\citep{pipatsrisawat2008new}}
            (PC);
        
        % Paper results
        \draw[arrow_style, oiBlue]
            (SDPC) --
            node[edge_label, midway, left] {Theorem~\ref{thm:structured_separation}}
            (SDPUnC);
    
        \draw[arrow_style, oiBlue]
            (PC) --
            node[edge_label, midway, right] {Theorem~\ref{thm:decomposable_separation}}
            (PUnC);
    
        \draw[arrow_style, oiBlue]
            (SDPUnC) --
            node[edge_label, midway, below] {Theorem~\ref{thm:structured_punc_separation}}
            (PUnC);
            
        % Incomparability line (bypassing arrow_style to guarantee no arrowheads)
        \draw[-, line width=1.2pt, oiBlue]
            (SDPUnC) --
            node[edge_label, midway, left=15pt] {Corollary~\ref{clr:sdpunc_pc_incomparability}}
            node[midway, font=\Large\bfseries, fill=white, inner sep=1pt] {$\boldsymbol{\times}$}
            (PC);
    
    \end{tikzpicture}

    \caption{
        Succinctness map between \punc{} classes and probabilistic circuit classes.
        An edge $\mathbf{L}_1 \rightarrow \mathbf{L}_2$ indicates that
        $\mathbf{L}_2$ is strictly more succinct than $\mathbf{L}_1$:
        every $\mathbf{L}_1$ circuit can be simulated by an $\mathbf{L}_2$ circuit
        with at most polynomial overhead, whereas some distributions admit
        poly-size representations in $\mathbf{L}_2$ but require
        exponential-size representations in~$\mathbf{L}_1$.
        A line with a cross between two classes indicates that they are incomparable: neither can simulate the other without exponential overhead.
    }
    \label{fig:succinctness_map_intro}
\end{figure}
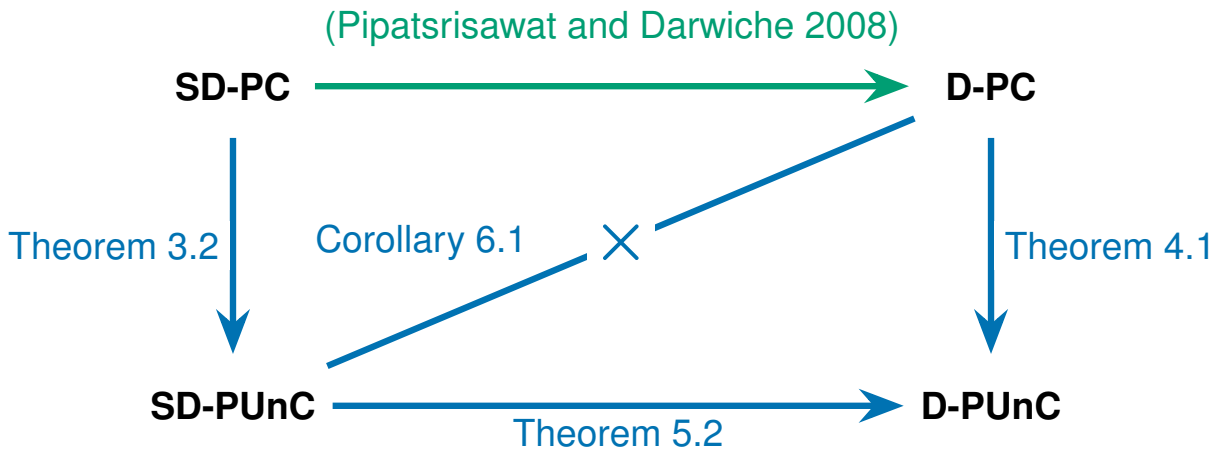

Our contributions establish the exponential separations summarized in Figure~\ref{fig:succinctness_map_intro},
where we distinguish between circuits adhering to the property of structured decomposability ({\sffamily SD}) and circuits adhering to the weaker decomposability ({\sffamily D}) property.
We provide formal definitions in Section~\ref{sec:preliminaries}.
\textbf{First}, we show that \sdpuncs are exponentially more succinct than \sdpcs (Section~\ref{sec:structured_separation}).
\textbf{Second}, that \dpuncs are exponentially more succinct than \dpcs (Section~\ref{sec:decomposability}).
\textbf{Third}, that \dpuncs are exponentially more succinct than \sdpuncs (Section~\ref{sec:nonmonotonicity}).
This third separation mirrors the corresponding result for probabilistic circuits between \sdpcs and \dpcs by \citet{pipatsrisawat2008new}.

Together with our \textbf{fourth} contribution on the incomparability between \sdpuncs and \dpcs (Section~\ref{sec:incomparability}), these results map the principal succinctness relationships within the \punc family and between \puncs and monotone \pcs.

\section{Preliminaries on Positive Unital Circuits}
\label{sec:preliminaries}

Positive unital circuits extend the scalar computations of classical probabilistic circuits to matrix-valued computations.
Much of the material in this section follows the work of \citet{zuidberg2025quantum}, where \puncs were introduced.
We also refer the reader to \citep{vergari2021compositional} for a broader overview of the monotone circuit literature.

\begin{definition}[Positive Semidefinite Matrix]
    \label{def:psd}
	An $n \times n$ Hermitian complex matrix $M$ is said to be positive semidefinite (PSD) if, for all non-zero $\mathbf{z} \in \C^n$, we have
	$
		\mathbf{z}^* M \mathbf{z} \ge 0
    $,
    with $\mathbf{z}^*$ denoting the conjugate transpose of $\mathbf{z}$.
\end{definition}

\begin{definition}[{POVM~\citep{nielsen2010quantum}}]
	\label{def:povm}
	A positive operator-valued measure
	% with a finite number of elements acting on a finite-dimensional Hilbert space $\mathcal{H}$,
	is a set of PSD  matrices $\{E(i)\}_{i=1}^{N}$ that sum to the identity:
	\(
		\sum_{i=1}^{N} E(i) = \identity
	\).
\end{definition}

In order to compose and transform these matrix-valued quantities inside a circuit, we require maps that preserve positivity.
Quantum operations~\citep{nielsen2010quantum} provide a standard class of such transformations and admit a convenient linear algebra representation.

\begin{definition}[Quantum Operation {\citep{kraus1983states}}]
    \label{def:quantum_operation}
    Let $\mathcal{H}$ and $\mathcal{G}$ be finite-dimensional Hilbert
    spaces of dimensions $N$ and $M$, respectively.
    We denote by $\mathcal{L}(\mathcal{H})$ the vector space of linear operators from $\mathcal{H}$ to itself, and analogously for $\mathcal{L}(\mathcal{G})$.
    A quantum operation is a map of the form
    \begin{align}
        \qop : \mathcal{L}(\mathcal{H})
            \rightarrow \mathcal{L}(\mathcal{G})    
    \end{align}
    that admits a Kraus representation
    \begin{talign}
        \qop(A)
        =
        \sum_{j=1}^{D} K_j A K_j^{*},    
    \end{talign}
    for every $A \in \mathcal{L}(\mathcal{H})$, where
    $K_j : \mathcal{H} \to \mathcal{G}$ are Kraus operators satisfying
    $
        \sum_{j=1}^{D} K_jK_j^{*} = \identity_{\mathcal{G}},
    $
    and $D \leq NM$.
\end{definition}

\begin{definition}[Positive Unital Circuit]
	\label{def:dpunc}
	Let   $\xvars {=}  \{\xvar_1, \allowbreak \dots ,\allowbreak \xvar_{\numvar } \}$ be a set of discrete variables.
	A positive unital circuit is a computation graph consisting of three kinds of computational units:
	\textit{leaf}, \textit{product}, and \textit{sum}.
	Each product or sum unit receives inputs from a set of input units denoted by $\inputs(k)$.
	Each unit $k$ encodes a function $O_{k}(\xvars_k)$ with $\xvars_k {\subseteq} \xvars$ as follows:
	\begin{align*}
		{O}_k(\xvars_k) =
		\begin{cases}
			E_{\xvar_k}                                                           & \text{if $k$ leaf \inleaf}    \\
			O_{k_l}(\xvars_{k_l}) \otimes O_{k_r}  (\xvars_{k_r}) & \text{if $k$ product \inprod} \\
			\sum_{j\in\inputs(k)} \weight_{kj} \qop_{kj} (O_j(\xvars_j) ) & \text{if $k$ sum \insum}
		\end{cases}
		% \label{eq:def:circuit}
	\end{align*}
	where $E_{\xvar_k}$  denotes an element of a POVM, \ie leaves are univariate and each matrix of the POVM is associated with a value of the leaf's input).
    The symbol $\otimes$ denotes the Kronecker product.
    The $\qop_{kj}$ are quantum operations and the $\weight_{kj}$ are positive real-valued scalars and obey $\forall k: \sum_j \weight_{kj} {=}1$.
\end{definition}

In the general case the operators $O_k(\xvars_k)$ are positive semidefinite matrices.
\citet[Theorem 3.8]{zuidberg2025quantum} then showed that under the conditions given in Definition~\ref{def:quantum_operation} and Definition~\ref{def:dpunc} we can always construct a valid probability distribution as follows:
\begin{align}
    \Prob_k(\xvars_k) = \Trace [O_k(\xvars_k) \rho],
    \label{eq:trace_prob}
\end{align}
where $\rho$ is a density matrix~\citep{neumann1927wahrscheinlich,landau1927dampfungsproblem}, \ie it is positive semidefinite and has unit trace.
We also note that the expression in Equation~\ref{eq:trace_prob} is the special case of a quantum operation where the Hilbert space $\mathcal G$ has dimension $M=1$ (\cf Definition~\ref{def:quantum_operation}).

We now define circuit properties that we will be using throughout the paper and which are defined for positive unital circuits as well as for classical monotone probabilistic circuits (\cf Definition~\ref{def:probabilisticcircuit}).

\begin{definition}[Scope]
    \label{def:scope}
    The scope of a unit $k$, denoted by $\scope(k)$, is the set of variables appearing in the subcircuit rooted at $k$.
\end{definition}

\begin{definition}[Decomposability]\label{def:decomposability}
	A circuit is decomposable if the inputs of every product unit
	$k$ are sub-circuits over disjoint sets of variables:
	$\scope (k_l) \cap \scope (k_r) = \emptyset$ with $\{k_l, k_r\}= \inputs (k)$.
\end{definition}

\begin{definition}[Vtree]
    \label{def:vtree}
    Let $\vvars$ be a set of variables.
    A \textit{vtree} $T$ for $\vvars$ is a full binary tree whose leaves are in one-to-one correspondence with the variables in $\vvars$.
    For a node $t \in T$, we denote by $\vars(t)$ the set of variables under the subtree rooted at $t$.
\end{definition}

\begin{definition}[Structured Decomposability]
    \label{def:structured_decomposability}
    A decomposable circuit respects a vtree $T$ if, for every product unit $k$ with $\inputs(k)=\{i,j\}$, we have a node $t \in T$ such that $\scope(i) = \vars(t_l)$ and $\scope(j) = \vars(t_r)$.
    If a decomposable circuit respects a vtree, we call it \textit{structured decomposable}.
\end{definition}

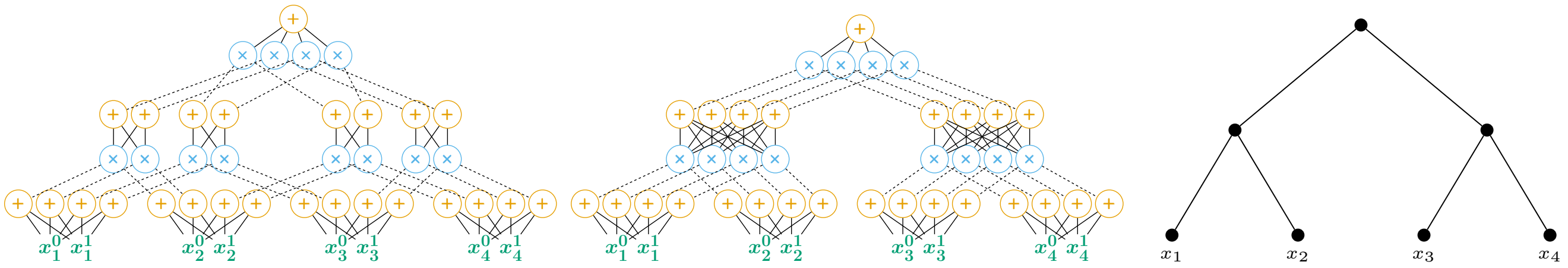
\begin{figure*}[ht]
    \centering

    \begin{minipage}[t]{0.35\textwidth}
        \centering
        \resizebox{\columnwidth}{!}{
    \tikzset{
        point/.style={circle,inner sep=0pt,minimum size=3pt,fill=red},
        % Use \Huge for the maximum size, and \pmb (poor man's bold) to artificially thicken the bold symbols
        sumnode/.style={node, oiOrange, font=\huge, execute at begin node={$\pmb{\boldsymbol{+}}$}},
        prodnode/.style={node, oiSkyBlue, font=\huge, execute at begin node={$\pmb{\boldsymbol{\times}}$}},
        leafnode/.style={
            rectangle,
            draw=none,
            fill=none,
            text=oiGreen,
            font=\fontsize{32}{36}\selectfont\boldmath,
            inner sep=1pt,
            outer sep=0pt
        }
    }
\centering
\begin{tikzpicture}

    % V1 and V2
    \node[sumnode, line width=\midlinewidth] (v11) {};
    \node[sumnode, line width=\midlinewidth, right=\halfdist of v11] (v12) {};
    \node[sumnode, line width=\midlinewidth, right=\halfdist of v12] (v13) {};
    \node[sumnode, line width=\midlinewidth, right=\halfdist of v13] (v14) {};
    \node[sumnode, line width=\midlinewidth, right=\middist of v14] (v21) {};
    \node[sumnode, line width=\midlinewidth, right=\halfdist of v21] (v22) {};
    \node[sumnode, line width=\midlinewidth, right=\halfdist of v22] (v23) {};
    \node[sumnode, line width=\midlinewidth, right=\halfdist of v23] (v24) {};

    \node[prodnode, line width=\midlinewidth, above=\smalldist of v14] (p121) {};
    \node[prodnode, line width=\midlinewidth, right=\halfdist of p121] (p122) {};

    \node[prodnode, line width=\midlinewidth, right=\middist of p122] (p131) {};
    \node[prodnode, line width=\midlinewidth, right=\halfdist of p131] (p132) {};

    \node[sumnode, line width=\midlinewidth, above=\smalldist of p121] (s121) {};
    \node[sumnode, line width=\midlinewidth, above=\smalldist of p122] (s122) {};

    \node[sumnode, line width=\midlinewidth, above=\smalldist of p131] (s131) {};
    \node[sumnode, line width=\midlinewidth, above=\smalldist of p132] (s132) {};

    %%%%% V3 and V4
    \node[sumnode, line width=\midlinewidth, right=\middist of v24] (v31) {};
    \node[sumnode, line width=\midlinewidth, right=\halfdist of v31] (v32) {};
    \node[sumnode, line width=\midlinewidth, right=\halfdist of v32] (v33) {};
    \node[sumnode, line width=\midlinewidth, right=\halfdist of v33] (v34) {};
    \node[sumnode, line width=\midlinewidth, right=\middist of v34] (v41) {};
    \node[sumnode, line width=\midlinewidth, right=\halfdist of v41] (v42) {};
    \node[sumnode, line width=\midlinewidth, right=\halfdist of v42] (v43) {};
    \node[sumnode, line width=\midlinewidth, right=\halfdist of v43] (v44) {};

    \node[prodnode, line width=\midlinewidth, above=\smalldist of v32] (p241) {};
    \node[prodnode, line width=\midlinewidth, right=\halfdist of p241] (p242) {};

    \node[prodnode, line width=\midlinewidth, right=\middist of p242] (p341) {};
    \node[prodnode, line width=\midlinewidth, right=\halfdist of p341] (p342) {};

    \node[sumnode, line width=\midlinewidth, above=\smalldist of p241] (s241) {};
    \node[sumnode, line width=\midlinewidth, above=\smalldist of p242] (s242) {};

    \node[sumnode, line width=\midlinewidth, above=\smalldist of p341] (s341) {};
    \node[sumnode, line width=\midlinewidth, above=\smalldist of p342] (s342) {};

    %%%% final root
    \node[prodnode, line width=\midlinewidth, above right= 2*\middist and -2.5pt of s132] (p12341) {};
    \node[prodnode, line width=\midlinewidth, right=\halfdist of p12341] (p12342) {};
    \node[prodnode, line width=\midlinewidth, right=\halfdist of p12342] (p12343) {};
    \node[prodnode, line width=\midlinewidth, right=\halfdist of p12343] (p12344) {};

    \node[sumnode, line width=\midlinewidth, above right=\smalldist and -1.5pt of p12342] (s12341) {};

    \edge[line width=\midlinewidth,dashed] {p12341} {s131, s241};
    \edge[line width=\midlinewidth,dashed] {p12342} {s121, s341};
    \edge[line width=\midlinewidth,dashed] {p12343} {s122, s342};
    \edge[line width=\midlinewidth,dashed] {p12344} {s132, s242};

    \edge[line width=\midlinewidth,left] {s12341} {p12341, p12342, p12343, p12344};

    %%%%%%%%%%%%%%%%%%%%%%%%%%%%
    % inputs

    \node[leafnode, line width=\midlinewidth, below=\smalldist of v12] (var11) {$x^0_1$};
    \node[leafnode, line width=\midlinewidth, below=\smalldist of v13] (var12) {$x^1_1$};

    \edge[line width=\midlinewidth,left] {var11} {v11, v12, v13, v14};
    \edge[line width=\midlinewidth,left] {var12} {v11, v12, v13, v14};

    \node[leafnode, line width=\midlinewidth, below=\smalldist of v22] (var21) {$x^0_2$};
    \node[leafnode, line width=\midlinewidth, below=\smalldist of v23] (var22) {$x^1_2$};

    \edge[line width=\midlinewidth,left] {var21} {v21, v22, v23, v24};
    \edge[line width=\midlinewidth,left] {var22} {v21, v22, v23, v24};

    \node[leafnode, line width=\midlinewidth, below=\smalldist of v32] (var31) {$x^0_3$};
    \node[leafnode, line width=\midlinewidth, below=\smalldist of v33] (var32) {$x^1_3$};

    \edge[line width=\midlinewidth,left] {var32} {v31, v32, v33, v34};
    \edge[line width=\midlinewidth,left] {var31} {v31, v32, v33, v34};

    \node[leafnode, line width=\midlinewidth, below=\smalldist of v42] (var41) {$x^0_4$};
    \node[leafnode, line width=\midlinewidth, below=\smalldist of v43] (var42) {$x^1_4$};

    \edge[line width=\midlinewidth,left] {var42} {v41, v42, v43, v44};
    \edge[line width=\midlinewidth,left] {var41} {v41, v42, v43, v44};

    %%%%%%%%%%%%%%%%%%%%%%%%%%%%
    % edges

    \edge[line width=\midlinewidth,dashed] {p121} {v11, v21};
    \edge[line width=\midlinewidth,dashed] {p122} {v12, v22};
    \edge[line width=\midlinewidth,dashed] {p131} {v13, v31};
    \edge[line width=\midlinewidth,dashed] {p132} {v14, v32};

    \edge[line width=\midlinewidth,left] {s121, s122} {p121, p122};
    \edge[line width=\midlinewidth,left] {s131, s132} {p131, p132};

    % V3/V4 edges
    \edge[line width=\midlinewidth,dashed] {p241} {v23, v41};
    \edge[line width=\midlinewidth,dashed] {p242} {v24, v42};
    \edge[line width=\midlinewidth,dashed] {p341} {v33, v43};
    \edge[line width=\midlinewidth,dashed] {p342} {v34, v44};

    \edge[line width=\midlinewidth,left] {s241, s242} {p241, p242};
    \edge[line width=\midlinewidth,left] {s341, s342} {p341, p342};

\end{tikzpicture}
}
    \end{minipage}
    \begin{minipage}[t]{0.35\textwidth}
        \centering
        \resizebox{\columnwidth}{!}{
    \tikzset{
        point/.style={circle,inner sep=0pt,minimum size=3pt,fill=red},
        % Use \Huge for the maximum size, and \pmb (poor man's bold) to artificially thicken the bold symbols
        sumnode/.style={node, oiOrange, font=\huge, execute at begin node={$\pmb{\boldsymbol{+}}$}},
        prodnode/.style={node, oiSkyBlue, font=\huge, execute at begin node={$\pmb{\boldsymbol{\times}}$}},
        leafnode/.style={
            rectangle,
            draw=none,
            fill=none,
            text=oiGreen,
            font=\fontsize{32}{36}\selectfont\boldmath,
            inner sep=1pt,
            outer sep=0pt
        }
    }
\centering

\begin{tikzpicture}

    \node[sumnode, line width=\midlinewidth] (v11) {};
    \node[sumnode, line width=\midlinewidth, right=\halfdist of v11] (v12) {};
    \node[sumnode, line width=\midlinewidth, right=\halfdist of v12] (v13) {};
    \node[sumnode, line width=\midlinewidth, right=\halfdist of v13] (v14) {};
    \node[sumnode, line width=\midlinewidth, right=\middist of v14] (v21) {};
    \node[sumnode, line width=\midlinewidth, right=\halfdist of v21] (v22) {};
    \node[sumnode, line width=\midlinewidth, right=\halfdist of v22] (v23) {};
    \node[sumnode, line width=\midlinewidth, right=\halfdist of v23] (v24) {};

    \node[prodnode, line width=\midlinewidth, above=\smalldist of v14] (p121) {};
    \node[prodnode, line width=\midlinewidth, right=\halfdist of p121] (p122) {};
    \node[prodnode, line width=\midlinewidth, right=\halfdist of p122] (p123) {};
    \node[prodnode, line width=\midlinewidth, right=\halfdist of p123] (p124) {};

    \node[sumnode, line width=\midlinewidth, above=\smalldist of p121] (s121) {};
    \node[sumnode, line width=\midlinewidth, above=\smalldist of p122] (s122) {};
    \node[sumnode, line width=\midlinewidth, above=\smalldist of p123] (s123) {};
    \node[sumnode, line width=\midlinewidth, above=\smalldist of p124] (s124) {};

    % edges
    \edge[line width=\midlinewidth,dashed] {p121} {v11, v21};
    \edge[line width=\midlinewidth,dashed] {p122} {v12, v22};
    \edge[line width=\midlinewidth,dashed] {p123} {v13, v23};
    \edge[line width=\midlinewidth,dashed] {p124} {v14, v24};

    \edge[line width=\midlinewidth,left] {s121, s122, s123, s124} {p121, p122, p123, p124};

    %%%%% V3 and V4
    \node[sumnode, line width=\midlinewidth, right=\middist of v24] (v31) {};
    \node[sumnode, line width=\midlinewidth, right=\halfdist of v31] (v32) {};
    \node[sumnode, line width=\midlinewidth, right=\halfdist of v32] (v33) {};
    \node[sumnode, line width=\midlinewidth, right=\halfdist of v33] (v34) {};
    \node[sumnode, line width=\midlinewidth, right=\middist of v34] (v41) {};
    \node[sumnode, line width=\midlinewidth, right=\halfdist of v41] (v42) {};
    \node[sumnode, line width=\midlinewidth, right=\halfdist of v42] (v43) {};
    \node[sumnode, line width=\midlinewidth, right=\halfdist of v43] (v44) {};

    \node[prodnode, line width=\midlinewidth, above=\smalldist of v33] (p341) {};
    \node[prodnode, line width=\midlinewidth, right=\halfdist of p341] (p342) {};
    \node[prodnode, line width=\midlinewidth, right=\halfdist of p342] (p343) {};
    \node[prodnode, line width=\midlinewidth, right=\halfdist of p343] (p344) {};

    \node[sumnode, line width=\midlinewidth, above=\smalldist of p341] (s341) {};
    \node[sumnode, line width=\midlinewidth, above=\smalldist of p342] (s342) {};
    \node[sumnode, line width=\midlinewidth, above=\smalldist of p343] (s343) {};
    \node[sumnode, line width=\midlinewidth, above=\smalldist of p344] (s344) {};

    % edges
    \edge[line width=\midlinewidth,dashed] {p341} {v31, v41};
    \edge[line width=\midlinewidth,dashed] {p342} {v32, v42};
    \edge[line width=\midlinewidth,dashed] {p343} {v33, v43};
    \edge[line width=\midlinewidth,dashed] {p344} {v34, v44};

    \edge[line width=\midlinewidth,left] {s341, s342, s343, s344} {p341, p342, p343, p344};

    %%%% final root
    \node[prodnode, line width=\midlinewidth, above right= 1.5*\middist and 17.5pt of s124] (p12341) {};
    \node[prodnode, line width=\midlinewidth, right=\halfdist of p12341] (p12342) {};
    \node[prodnode, line width=\midlinewidth, right=\halfdist of p12342] (p12343) {};
    \node[prodnode, line width=\midlinewidth, right=\halfdist of p12343] (p12344) {};

    \node[sumnode, line width=\midlinewidth, above right=\smalldist and -1.5pt of p12342] (s12341) {};

    \edge[line width=\midlinewidth,dashed] {p12341} {s121, s341};
    \edge[line width=\midlinewidth,dashed] {p12342} {s122, s342};
    \edge[line width=\midlinewidth,dashed] {p12343} {s123, s343};
    \edge[line width=\midlinewidth,dashed] {p12344} {s124, s344};

    \edge[line width=\midlinewidth,left] {s12341} {p12341, p12342, p12343,p12344};

    %%%%%%%%%%%%%%%%%%%%%%%%%%%%
    % inputs

    \node[leafnode, line width=\midlinewidth, below=\smalldist of v12] (var11) {$x^0_1$};
    \node[leafnode, line width=\midlinewidth, below=\smalldist of v13] (var12) {$x^1_1$};

    \edge[line width=\midlinewidth,left] {var11} {v11, v12, v13, v14};
    \edge[line width=\midlinewidth,left] {var12} {v11, v12, v13, v14};

    \node[leafnode, line width=\midlinewidth, below=\smalldist of v22] (var21) {$x^0_2$};
    \node[leafnode, line width=\midlinewidth, below=\smalldist of v23] (var22) {$x^1_2$};

    \edge[line width=\midlinewidth,left] {var21} {v21, v22, v23, v24};
    \edge[line width=\midlinewidth,left] {var22} {v21, v22, v23, v24};

    \node[leafnode, line width=\midlinewidth, below=\smalldist of v32] (var31) {$x^0_3$};
    \node[leafnode, line width=\midlinewidth, below=\smalldist of v33] (var32) {$x^1_3$};

    \edge[line width=\midlinewidth,left] {var32} {v31, v32, v33, v34};
    \edge[line width=\midlinewidth,left] {var31} {v31, v32, v33, v34};

    \node[leafnode, line width=\midlinewidth, below=\smalldist of v42] (var41) {$x^0_4$};
    \node[leafnode, line width=\midlinewidth, below=\smalldist of v43] (var42) {$x^1_4$};

    \edge[line width=\midlinewidth,left] {var42} {v41, v42, v43, v44};
    \edge[line width=\midlinewidth,left] {var41} {v41, v42, v43, v44};

\end{tikzpicture}
}
    \end{minipage}
    \begin{minipage}[t]{0.29\textwidth}
        \centering
        \resizebox{0.9\linewidth}{!}{
	\begin{tikzpicture}[
			dot/.style = {circle, draw, fill, minimum size=4pt, inner sep=0pt},
			level distance=1.25cm,
			level 1/.style={sibling distance=3cm},
			level 2/.style={sibling distance=1.5cm},
			scale=1
		]

		\node[dot] (00) {}
		child {node[dot] (10) {}
				child {node[dot] (20) {}}
				child {node[dot] (21) {}}
			}
		child {node[dot] (11) {}
				child {node[dot] (22) {}}
				child {node[dot] (23) {}}
			};

		\node[below= 0.1 of 20, inner sep=0pt] (X1) {\tiny{$x_1$}};
		\node[below= 0.1 of 21, inner sep=0pt] (x2) {\tiny{$x_2$}};
		\node[below= 0.1 of 22, inner sep=0pt] (x3) {\tiny{$x_3$}};
		\node[below= 0.1 of 23, inner sep=0pt] (x4) {\tiny{$x_4$}};
	\end{tikzpicture}
}
    \end{minipage}

    \caption{
        Graphical comparison of decomposable circuits over four binary variables~\citep{zuidberg2025quantum}.
        \textbf{Left:} a decomposable but non-structured circuit.
        The leaf units at the bottom are first passed individually through sum units.
        The second layer contains four blocks of computation units, $\kappa_1,\kappa_2,\kappa_3,$ and $\kappa_4$, with scopes $\scope(\kappa_1)=\{\xvar_1,\xvar_2\}$, $\scope(\kappa_2)=\{\xvar_1,\xvar_3\}$, $\scope(\kappa_3)=\{\xvar_2,\xvar_4\}$, and $\scope(\kappa_4)=\{\xvar_3,\xvar_4\}$.
        At the root, the block $\kappa_{\Root}$ has scope $\scope(\kappa_{\Root})=\{\xvar_1,\xvar_2,\xvar_3,\xvar_4\}$.
        \textbf{Middle:} a structured decomposable circuit with the same leaves and root scope, but whose second layer follows a single consistent partition, represented by two blocks $\kappa_1$ and $\kappa_2$ with scopes $\scope(\kappa_1)=\{\xvar_1,\xvar_2\}$ and $\scope(\kappa_2)=\{\xvar_3,\xvar_4\}$.
        We slightly abuse notation by applying $\scope(\cdot)$ to blocks of computation units rather than to individual units.
        \textbf{Right:} A (balanced) vtree over variables $\{\xvar_1, \xvar_2, \xvar_3, \xvar_4\}$, which is respected by the structured decomposable circuit in the middle.
    }
    \label{fig:d_sd_circuits}
\end{figure*}

The distinction between the properties of decomposability and structured decomposability is illustrated in Figure~\ref{fig:d_sd_circuits}.
In the decomposable but non-structured circuit, different product units with the same scope may partition that scope in different ways.
In the structured circuit, all such product units follow a consistent hierarchical decomposition, \ie a vtree.
This additional regularity is central to the succinctness comparisons developed later in the paper.

Finally, we recall the classical probabilistic circuit formalism that will serve as the monotone baseline for our comparisons.
Its graph structure closely parallels that of a \punc, but the values propagated through the circuit are non-negative scalars rather than positive semidefinite matrices, and sum units perform ordinary weighted combinations.

\begin{definition}[Probabilistic Circuit]
	\label{def:probabilisticcircuit}
	Let   $\xvars =  \{\xvar_1, \allowbreak \dots ,\allowbreak \xvar_{\numvar } \}$ be a set of discrete variables.
	A probabilistic circuit is a computation graph consisting of three kinds of computational units:
	\textit{leaf}, \textit{product}, and \textit{sum}.
	Each product or sum unit receives inputs from a set of input units denoted by $\inputs(k)$.
	Each unit $k$ encodes a function $p_k(\xvars_k)$ with $\xvars_k {\subseteq} \xvars$ as follows:
	\begin{align*}
		p_k(\xvars_k)=
		\begin{cases}
			f_k({\xvar_k})                                                & \text{if $k$ leaf \inleaf}    \\
			p_{k_l}(\xvars_{k_l})  p_{k_r} (\xvars_{k_r}) & \text{if $k$ product \inprod} \\
			\sum_{j\in\inputs(k)} \weight_{kj} p_j(\xvars_j)      & \text{if $k$ sum \insum}
		\end{cases}
		% \label{eq:def:circuit}
	\end{align*}
	where $f_{\xvar_k}$  denotes a parametrized function (poly-size in \numvar) such that $\sum_{\xvar_k} f_{\xvar_k}{=}1$ and where $\forall k{:} \sum_{j\in\inputs(k)} \weight_{kj} {=} 1$ and  $\forall k, j: \weight_{kj}\in \mathbb{R}_{\geq 0}$.
\end{definition}

Throughout the paper we assume \textit{smooth} circuits.

\begin{definition}[Smoothness]
    A circuit is smooth if the inputs of every sum unit $k$ are sub-circuits over the same set of variables: $\forall i, j \in \inputs(k): \scope(i)= \scope(j)$.
\end{definition}

\section{Separating \sdpcs and \sdpuncs}
\label{sec:structured_separation}

As discussed in Section~\ref{sec:preliminaries}, \puncs and \pcs share the same basic circuit structure, but differ in the quantities propagated through the circuit.
While \pcs operate on non-negative scalars, \puncs operate on positive semidefinite matrices.
Since a non-negative scalar can be identified with a $1 {\times} 1$ PSD matrix, \puncs naturally generalize \pcs.

This relationship was formalized by \citet[Proposition~4.10]{zuidberg2025quantum}, who established an isomorphism between \pcs and \diagpuncs.
Concretely, probabilistic circuits correspond to positive unital circuits whose computations are closed over diagonal PSD matrices.
Consequently, \dpcs and \diagdpuncs can simulate one another with at most polynomial overhead while preserving structural properties such as (structured) decomposability.

It therefore remains to determine whether allowing arbitrary, rather than exclusively diagonal, PSD matrices yields a genuine succinctness advantage.
We now answer this question affirmatively for structured decomposable circuits.

In order to prove that \sdpuncs are strictly more expressive than \sdpcs, a function that admits a compact \sdpunc representation but remains hard for arbitrary \sdpcs is required.
For this purpose, we use the unique-disjointness function~\citep{de2003nondeterministic}, also considered by \citet{loconte2024subtractive}.

\begin{definition}[Graph Unique Disjointness]
    \label{def:udisj}
    For a graph $G_n=(V_n,E_n)$, define
    $
        \udisjgn :
        \{0,1\}^n
        \to
        \mathbb{R}_{\geq 0}
    $
    by
    \begin{align}
        \udisjgn(\xvars)
        \coloneqq
        \left(
            1-\sum_{(u,v)\in E_n} \xvar_u\xvar_v
        \right)^2, \quad |V_n| = n.
        \label{eq:udisj}
        \nonumber
    \end{align}
    Here, $\xvars=\{ \xvar_v\}_{v\in V}$ is the indicator vector of a subset of vertices: $\xvar_v=1$ if $v$ is selected and $\xvar_v=0$ otherwise.
    Consequently, $\sum_{(u,v)\in E}\xvar_u\xvar_v$ counts the edges induced by the selected vertices, and $\udisjgn(\xvars)=0$ exactly when they induce a unique edge.
\end{definition}

We can then obtain a probability distribution via:

\begin{talign}
    \nonumber
    \Prob_{G_n}(\xvars)
    &\coloneqq
    \nicefrac{\udisjgn(\xvars)}{Z_\udisjgn}
    \\
    Z_\udisjgn
    &\coloneqq
    \sum_{\xvars\in\{0,1\}^{V_n}}
    \udisjgn(\xvars)    
\end{talign}

The normalization constant $Z_\udisjgn$ can be computed using the closed formula described in Appendix~\ref{app:norm_const_UDISJ}.

We now use the normalized unique-disjointness distributions to separate the two circuit classes.

\begin{restatable}[Structured Circuits Separation]{theorem}{thmstructuredseparation}
    \label{thm:structured_separation}
    Every \sdpc can be simulated by an \sdpunc with at most polynomial overhead.
    Moreover, there exists a family of distributions \(\{\Prob_{G_n}\}_{n\geq 1}\) admitting poly-size \sdpunc representations but requiring \sdpc representations of size \(2^{\Omega(n)}\).    
    Hence,
    \begin{align*}
        \sdpc < \sdpunc .
        \tag*{\qedhere}
    \end{align*}
\end{restatable}

\begin{proof}[Proof Sketch]
    The inclusion follows from \sdpcs being a subset of \sdpuncs; specifically \diagdpuncs.
    We prove the proper inclusion by choosing function $\udisjgn$ from \citet[Theorem~1]{loconte2024subtractive}, for which the authors that prove no \sdpcs admits a poly-size representation for $\udisjgn$, but that there is a subclass of \sdpuncs \citep[Proposition~4.3]{zuidberg2025quantum} that are capable of representing such function tractably.
    Therefore, we have a strict separation between \sdpuncs and \sdpcs.
\end{proof}

    \begin{proofpointer}
            Full proof in Appendix~\ref{sec:proof:thm:structured_separation}.
    \end{proofpointer}

Theorem~\ref{thm:structured_separation} places \sdpuncs within a broader pattern of structured non-monotone formalisms that subsume both monotone and squared representations.
The argument follows the same containment-plus-separation pattern used by \citet[Corollary~1]{wang2025relationship}: once a class efficiently represents both monotone and squared circuits, the known separation between these subclasses yields a strict succinctness advantage over either one individually.
A closely related perspective is implicit in the construction of \citet[Definition 5]{loconte2025sum}.
% , which contains both \sdpcs and \socss as special cases.
Our result establishes the analogous relationship within the \punc hierarchy.

\section{Separating \dpcs and \dpuncs}
\label{sec:decomposability}

Section~\ref{sec:structured_separation} showed that \sdpuncs are strictly more succinct than \sdpcs, paralleling related results for structured-decomposable non-monotone circuits~\citep{wang2025relationship,loconte2025sum}.
Unlike these formalisms, however, \puncs are not restricted to structured
decomposability.
It is not immediate that the separation persists for general decomposable circuits, since the lower bound used in Section~\ref{sec:structured_separation} applies only to structured-decomposable PCs.

\begin{restatable}[Decomposable Circuits Separation]{theorem}{thmdecomposableseparation}
    \label{thm:decomposable_separation}
    Every \dpc can be simulated by a \dpunc with at most polynomial overhead.
    Moreover, there exists a family of distributions \(\{\Prob_{G_n}\}_{n\geq 1}\) admitting poly-size \dpunc representations but requiring \dpc representations of size \(2^{\Omega(n)}\).
    Hence,
    \[
        \dpc < \dpunc .
        \tag*{\qedhere}
    \]
\end{restatable}

\begin{proof}
    
    As \dpcs and \diagdpuncs are isomorphic \citep[Proposition~4.10]{zuidberg2025quantum}, every \dpc can be represented as a \diagdpunc, and therefore as a \dpunc, with at most polynomial overhead.
    This proves
    \begin{align}
        \nonumber
        \dpc \le \dpunc .
    \end{align}

    It remains to show that the converse simulation does not hold.
    Let $\{G_n\}_{n\geq 1}$ be a family of constant-degree expander graphs, where $G_n=(V_n,E_n)$ and $|V_n|=n$.
    The construction underlying \citet[Theorem~1]{loconte2024subtractive} gives a poly-size structured-decomposable squared non-monotone circuit representation of $\udisjgn$.
    
    As established in the proof of Theorem~\ref{thm:structured_separation}, every such circuit can be represented as an \sdpunc with at most polynomial overhead.
    Since every \sdpunc is also a \dpunc, and normalization by $Z_{G_n}$ preserves polynomial size, it follows that $\Prob_{G_n}$ admits a poly-size \dpunc representation.

Now, we prove the lower bound for \dpcs.
Let \(C_n\) be an arbitrary \dpc representing \(\Prob_{G_n}\), and write \(s_n \coloneqq |C_n|\).
Introduce formal indicator variables
\(
    \{z_{v,0},z_{v,1} \mid v\in V_n\},
\)
and define the network polynomial associated with
\(\udisjgn\):
\begin{align}
    P_{G_n}(\mathbf z)
    \coloneqq
    \sum_{\xvars\in\{0,1\}^{V_n}}
    \udisjgn(\xvars)
    \prod_{v\in V_n} z_{v,\xvar_v}.
    \label{eq:udisj_network_polynomial}
\end{align}

By the standard completion transformation \citep{martens2014expressive}, we may assume, with at most polynomial overhead, that \(C_n\) is smooth.

View \(C_n\) as a monotone arithmetic circuit over its non-negative
leaf functions.
For each binary univariate leaf \(g(x_i)\), substitute
\(
    g(0)z_{i,0}+g(1)z_{i,1},
\)
while leaving all sum and product units unchanged.
Since \(g(0),g(1)\geq 0\), this substitution preserves monotonicity.
The resulting arithmetic circuit has size \(\poly(s_n,n)\) and computes
\(
    \frac{P_{G_n}(\mathbf z)}{Z_{G_n}}
\)
\citep{darwiche2000differential,martens2014expressive}.
Multiplying its output by the positive constant \(Z_{G_n}\) therefore yields a monotone arithmetic circuit of size \(\poly(s_n,n)\) computing \(P_{G_n}(\mathbf z)\).

The polynomial in Equation~\ref{eq:udisj_network_polynomial} is precisely the graph polynomial considered by \citet[Corollary~2.8]{cavalar2026negations}.
They show that, when \(G_n\) is an \(n\)-vertex expander, every monotone arithmetic circuit computing \(P_{G_n}\) has size \(2^{\Omega(n)}\).
Hence, for some fixed polynomial \(p\),
\(
    p(s_n,n)\geq 2^{\Omega(n)}.
\)
Because \(p\) has constant degree, it follows that \(s_n = 2^{\Omega(n)}\).

Therefore, the family \(\{\Prob_{G_n}\}_n\) admits polynomial-size
\dpunc representations but requires exponential-size \dpc
representations.
Consequently,
\[
    \dpunc \nleq \dpc.
    \tag*{\qedhere}
\]
\end{proof}

Theorem~\ref{thm:decomposable_separation} shows that the succinctness advantage of \puncs is not an artifact of structured decomposability.
Even when arbitrary decompositions are permitted, \dpuncs can represent distributions that require exponentially large \dpcs.
Together with Theorem~\ref{thm:structured_separation}, this establishes that the additional expressive power provided by non-monotone computation persists under both structured and non-structured decomposable representations.

\section{Separating \sdpuncs and \dpuncs}
\label{sec:nonmonotonicity}

In order to show a separation between \sdpuncs and \dpuncs, we follow a strategy analogous to Section~\ref{sec:decomposability}.
Namely, we first define a test function for which we show a polynomial upper bound for \dpuncs and an exponential lower bound for \sdpuncs.
This yields the desired separation.
The test function on which we build the proof is the circular bit shift function (CBS)~\citep{fortune1978complexity}.

\begin{restatable}[$\cbsn$]{definition}{defcbs}\label{def:cbs}
    The $n$-point circular bit-shift ($\cbsn$) is a Boolean function over three sets of variables $\xvars, \yvars, \svars$, each belonging to $\{ 0,1 \}^n$, and represents the equality between $\xvars$ and $\yvars$ under a fixed shift value $\svars$ encoded as one-hot bit vector.
    Formally, we have:
    \begin{align}
        &\phantom{{}={}}
        \cbsn(\xvars, \yvars, \svars)
        \label{eq:pcbs}
        \\
        &{=} 
        \begin{cases}
            1
            &
            \text{
                if $\sum_{j=1}^n s_j {=} 1$ and $\forall i {\in} \{1 \dots, n\}: x_i {=} y_{\langle i {+} \sigma  \rangle_n}$
            }
            \\
            0
            &
            \text{
                 else
            }
            \end{cases}.
        \nonumber
    \end{align}
    The first condition for the non-zero case means that exactly one of the Boolean variables in $\svars$ is $1$.
    For the second condition, $\sigma$ denotes the index retrieving the sole non-zero entry in $\svars$,
    and  $\langle k \rangle_n$ means that $k$ is wrapped into an index set $\{1,\dots, n\}$.
    For instance, one can choose $\langle k \rangle_n = 1+((k-1) \mod n)$.
\end{restatable}

We can again define a probability distribution for the CBS function where we distribute the probability mass uniformly over all non-zero function evaluations:
\begin{align}
    \nonumber
    \pcbsn(\xvars, \yvars, \svars)
    \coloneqq
    \frac
    {
        \cbsn(\xvars, \yvars, \svars)
    }{
        Z_{\cbsn}
    },
    \quad
    Z_{\cbsn} = n2^n
\end{align}

\begin{restatable}[Structured PUnC Separation]{theorem}{thmstructuredpuncseparation}
    \label{thm:structured_punc_separation}
    Every \sdpunc can be simulated by a \dpunc with at most polynomial overhead.
    Moreover, the family \(\{\pcbsn \}_{n\geq 1}\) admits poly-size \dpunc representations, whereas every \sdpunc representation of \( \pcbsn \) has size \(2^{\Omega(n)}\).
    Hence,
    \begin{align}    
        \sdpunc < \dpunc .
        \tag*{\qedhere}
    \end{align}
\end{restatable}

\subsection{\dpunc Upper Bound}

We start the proof of Theorem~\ref{thm:structured_punc_separation} by showing an upper bound for the \dpunc representation.
If there exists a family of \dpuncs that can represent the distribution $\pcbsn$ in polynomial size in $n$ it means that the most succinct representation for \dpuncs is upper bounded by this family and is, thus, succinct.
Formally,

\begin{restatable}[\dpc Upper Bound]{lemma}{lemmacbsupperbound}
    \label{lemma:pcbs_upper_bound}
    The family \(\{\pcbsn\}_{n\geq 1}\) admits polynomial-size \dpc representations.
    Moreover, since \dpcs are a subset of \dpuncs, we have that \dpuncs also admit polynomial-size representations.
\end{restatable}

\begin{proof}
    Fix a shift value \(\sigma\in\{1,\ldots,n\}\).
    The corresponding fixed-shift function can be represented by a poly-size OBDD using a variable ordering that successively compares each pair
    \(x_i, y_{\langle i+\sigma\rangle_n}\)~\citep{akers1978binary}.
    
    We turn this OBDD into a probabilistic OBDD as follows.
    The shift variables are fixed deterministically to the one-hot encoding of \(\sigma\).
    Each variable \(x_i\) is assigned either value with probability \(1/2\),
    while \(y_{\langle i+\sigma\rangle_n}\) is then fixed deterministically to the value of \(x_i\).
    Hence, each satisfying assignment for the fixed shift \(\sigma\) receives probability \(2^{-n}\).

    Finally, we combine the \(n\) fixed-shift probabilistic OBDDs using a root sum unit with weight \(\nicefrac{1}{n}\) for each component.
    Every satisfying assignment of \(\cbsn\) therefore receives probability \(\nicefrac{1}{n2^{n}}\) while every non-satisfying assignment receives probability zero.
    The resulting circuit thus represents \(\pcbsn\).

    Since the circuit is a mixture of \(n\) poly-size OBDDs, its size is polynomial in \(n\).
    It is a \dpc and, by the diagonal embedding of \dpcs into \dpuncs, also yields a polynomial-size \dpunc representation.
\end{proof}

We note that the reasoning in the proof does not work for \sdpuncs, as a mixture of OBDDs with different variable orderings is not structured decomposable anymore.

\subsection{Intermezzo: Flattening \puncs}

A common approach in the probabilistic circuits literature is to flatten the recursively nested sum-product computations into a representation with a single sum over a single product~\citep{darwiche2000differential,zhao2016unified,kimmig2017algebraic} in order to understand certain properties.
Classically, these sums and products are performed over scalars.
We now generalize this approach for \puncs and handle general linear operators.
This will facilitate the proof for the lower bound on \sdpuncs.

\begin{definition}[Induced Tree]
    \label{def:induced_tree}
    An induced tree $\itree$ of a \dpunc is obtained by starting at the root and recursively retaining all input edges at each reached product unit and exactly one input edge at each reached sum unit.
    The tree consists of the retained edges and the units reached through this procedure.
\end{definition}

\begin{restatable}[Decomposition via Induced Trees]{lemma}{lemmapuncinducedtree}
    \label{lemma:punc_induced_tree}
    Consider a \dpunc \(C\) with root operator \(O_{\Root}(\vvars)\),
    and let \(\itreeset\) be the set of induced trees of \(C\).
    Then
    \begin{align}
        O_{\Root}(\vvars)
        =
        \sum_{\itree\in\itreeset}
        \Psi_{\itree}
        \left[
            \bigotimes_{ \ell\in\leaves(\itree)}
            O_\ell(\vvar_\ell)
        \right],
        \label{eq:induced_tree_decomposition}
    \end{align}
    where each \(\Psi_{\itree}\) is a linear map from the tensor product of the leaf-operator spaces of \(\itree\) to the operator space at the root.
\end{restatable}

\begin{proofpointer}
    The proof can be found in Appendix~\ref{sec:proof:lemma:punc_induced_tree}.
\end{proofpointer}

This decomposition over induced trees provided in \citep{zhao2016unified} constitutes the classical analogue for monotone probabilistic circuits to the decomposition in Lemma~\ref{lemma:punc_induced_tree}.
We use this decomposition in order to prove Lemma~\ref{lemma:punc_decomposition} but showing the existence of the notion of an induced tree decomposition for \puncs is of interest in its own right.

We continue by adapting the notion of \textit{v-nodes} from \citep{pipatsrisawat2010lower}:
\begin{definition}[V-Nodes]
    \label{def:vnode}
    Consider a \dpunc encoding a function $f(\vvars)$ and let $\xvars \subseteq \vvars$.
    We then say that a computation unit $k$ in the circuit is a v-node with respect to $\xvars$ if the following two conditions hold:
    \begin{enumerate*}[label=\arabic*)]
        \item $\scope (k) \subseteq \xvars$, and
        \item there is a path from $k$ to the root on which every node strictly above $k$ has scope not contained in $\xvars$.
    \end{enumerate*}    
    We denote the set of all v-nodes with respect to $\xvars$ by $\vnodes(\xvars)$.
\end{definition}

The second condition makes a v-node the highest unit whose scope is contained in $\xvars$ on at least one path to the root.
For instance, consider the circuit in the middle of Figure~\ref{fig:d_sd_circuits}, where we have $\vvars = \{x_1, x_2, x_3, x_4 \}$.
Suppose now that we would like the v-nodes for $\xvars = \{x_3, x_4 \}$.
The second condition ensures that only the four sum units in the second layer on the right are added as elements to $\vnodes(\{x_3, x_4 \})$ and none of the product units just below.

The $\vnodes(\cdot)$ functions can be seen as the \say{inverse} of the $\scope(\cdot)$ function: instead of associating variables with a computation unit, it associates computation units with a variable set.

With the concept of v-nodes established, we can now define a decomposition over v-nodes for \sdpuncs; in contrast to the decomposition over induced trees in Lemma~\ref{lemma:punc_induced_tree}.

\begin{restatable}[\sdpunc Decomposition]{lemma}{lemmastructuredpuncdecomposition}
    \label{lemma:punc_decomposition}
    Consider an \sdpunc encoding a function \(f(\vvars)\), and let \(\{\xvars,\yvars\}\) be a partition inside the vtree of the circuit (\ie there is a node $t$ in the vtree such that $\xvars = \vars(t)$).
    Then the root operator can be decomposed as
    \begin{align}
        O_{\Root}(\vvars)
        =
        \sum_{i\in\vnodes(\xvars)}
        \mathcal{E}_{i,\yvars}\!\left[O_i(\xvars)\right],
        \label{eq:punc_decomposition}
    \end{align}
    where \(\mathcal{E}_{i,\yvars}\) is a linear map parametrized by \(\yvars\).
\end{restatable}

\begin{proofpointer}
    We give the full proof in Appendix~\ref{sec:proof:lemma:punc_decomposition}.
\end{proofpointer}

The decomposition in Lemma~\ref{lemma:punc_decomposition} reveals a critical property of \sdpuncs: all information regarding the variables in $\xvars$ must flow through the limited set of v-nodes before interacting with $\yvars$.
Consequently, the cardinality of $\vnodes(\xvars)$ fundamentally restricts the complexity of the cross-variable interactions the circuit can model.
If a target function requires highly complex dependencies between $\xvars$ and $\yvars$, a small number of v-nodes will be insufficient to represent them.
This bottleneck provides the exact mechanism needed to bound the circuit's size from below.

\subsection{\sdpunc Lower Bound}
\label{sec:sdpunc_lower_bound}

We start by demonstrating a lower bound for the number of v-nodes in an \sdpunc as a function of the matrix rank of its communication matrix.
To this end, consider a function
\begin{align}
    f: \Xvars \times \Yvars \to  \mathbb R_{\geq 0},
    \quad
    (\xvars,\yvars) \mapsto \Trace [O_{\Root}(\xvars, \yvars) \rho]
    \label{eq:def_f_xy_sdpunc}
\end{align}
represented by an \sdpunc.
The entries of the communication matrix of $f$ for a partition $\{\Xvars, \Yvars\}$ are defined as:
\begin{align}
    \comatrix_{f}^{\Xvars \mid \Yvars}(\xvars, \yvars) = f(\xvars, \yvars).
\end{align}
We assume that each element of $\Xvars$ and $\Yvars$ can be mapped to a unique index, which allows us to retrieve the entries of $\comatrix_{f}^{\Xvars \mid \Yvars}$.
In the case of $\xvars$ and $\yvars$ being bit-vectors, we have that $\comatrix_{f}^{\Xvars \mid \Yvars}$ is a $2^{|\Xvars|} {\times} 2^{|\Yvars|}$ matrix in $\mathbb R_{\geq 0}$.

\begin{definition}[Operator-Space Dimension]
    Let $k$ be a computation unit in a \punc, and let
    $O_k(\xvars_k) \in \mathcal{L}(\mathcal{G}_k)$.
    For a set of variables $\xvars$, we define its \textit{v-node operator-space dimension} as
    \begin{align}
        \osdim(\xvars)
        :=
        \max_{k \in \vnodes(\xvars)} \dim(\mathcal L( \mathcal G_k)),        
        \tag*{\qedhere}
    \end{align}
\end{definition}

\begin{restatable}[Lower-Bounding the Number of V-Nodes in \sdpuncs]{theorem}{thmstructuredlowerbound}
    \label{thm:structured_lower_bound}
    Let \(C\) be an \sdpunc representing \(f\) as in Equation~\ref{eq:def_f_xy_sdpunc}, and let \(\{\xvars,\yvars\}\) be a partition inside the vtree of the circuit.
    Then
    \begin{align*}
        |\vnodes(\xvars)|
        \geq
        \frac{\Rank(\comatrix_{f}^{\Xvars \mid \Yvars})}{\osdim(\xvars)}.
        \tag*{\qedhere}
    \end{align*}
\end{restatable}

\begin{proof}[Proof Sketch]
    The core idea of the proof consists in applying the decomposition from Lemma~\ref{lemma:punc_decomposition} to obtain a characterization of the communication matrix:
    \begin{equation}
        \nonumber
        \comatrix_{f}^{\Xvars \mid \Yvars}(\xvars, \yvars) = \sum_{i \in \vnodes(\xvars)} \Trace\Big[ \mathcal{E}_{i,\yvars}[O_i(\xvars)] \rho \Big]
    \end{equation}

    By taking advantage of the trace being an inner product, we can leverage the property that there must be an adjoint map of $\mathcal{E}_{i,\mathbf{y}}$ and we rewrite the term dependent on $O_i(\xvars)$ as:
    \begin{align}
        \Trace\Big[ \mathcal{E}_{i,\yvars}[O_i(\xvars)] \rho \Big] = \Trace\Big[ O_i(\xvars) \mathcal{E}_{i,\yvars}^\dagger[\rho] \Big].
    \end{align}

    Then we note that each operator $O_i(\xvars)$ is an element of the (finite) vector space $\mathcal L (\mathcal G_i)$.
    Therefore, we can rewrite $O_i$ with a fixed basis for this matrix space.
    By doing a similar process with the $\yvars$-dependencies, we obtain:
    \begin{align}
        \nonumber
        \comatrix_{f}^{\Xvars \mid \Yvars}(\xvars, \yvars) = \sum_{i \in \vnodes(\xvars)} \! \sum_{k=1}^{\dim (\mathcal L (\mathcal G_i))} \! a_{i,k}(\xvars) b_{i,k}(\yvars)
    \end{align}
    If we now interpret $a_{i,k}(\xvars)$ and $b_{i,k}(\yvars)$ as vectors indexed by $\xvars$ and $\yvars$, respectively, we can write:
    \begin{align}
        \comatrix_{f}^{\Xvars \mid \Yvars}
        {=}
        \sum_{i \in \vnodes(\xvars)} \sum_{k=1}^{\dim (\mathcal L (\mathcal G_i))}
        \alphavec_{i,k} {\otimes} \betavec_{i,k}^\top.
        \label{eq:punc_sort_of_schmidt_decomposition}
    \end{align}

    Given that $\dim (\mathcal L (\mathcal G_i))$ is by definition upper-bounded by $\osdim(\xvars)$, the right-hand side of Equation~\ref{eq:punc_sort_of_schmidt_decomposition} consists of at most ($|\vnodes(\xvars)|\cdot \osdim(\xvars)$) outer products.
    Since each of these outer products has matrix rank at most 1, it follows by the subadditivity of matrix ranks that
    \begin{equation}
        \nonumber
        \Rank(\comatrix_{f}^{\Xvars \mid \Yvars}) \le |\vnodes(\xvars)| \cdot \osdim(\xvars).
    \end{equation}   
    Rearranging the inequality yields Theorem~\ref{thm:structured_lower_bound}'s bound.
\end{proof}

\begin{proofpointer}
    We give the full proof in Appendix~\ref{sec:proof:thm:structured_lower_bound}.
\end{proofpointer}

We note that, when operations are restricted to scalars, \ie, when $\osdim(\xvars)=1$, this lower bound closely resembles that of \citet{pipatsrisawat2010lower} and \citep{bova2016knowledge}, the monotone setting of \sdpcs.
In the monotone case, however, a stronger lower bound can be obtained by requiring the functions $a_{i,k}(\xvars)$ and $b_{i,k}(\yvars)$ to be non-negative, yielding the notion of non-negative rank \citep{jukna2014boolean,yannakakis1991expressing}.

Non-negative rank is particularly useful for deriving stronger lower bounds for classical monotone formalisms, as it lower-bounds the rectangle cover number of the associated communication matrix \citep{jukna2014boolean}.
By contrast, the standard matrix rank used in Theorem~\ref{thm:structured_lower_bound} is more appropriate in the non-monotone setting:
it captures representations involving negative interactions and was already used by \citet{de2021compilation} to to prove lower bounds for scalar circuits that represent non-negative functions.

Moreover, we note that the algebraic expansion performed in the proof sketch shares a structural connection with the Schmidt decomposition from quantum information theory \citep{ekert1995entangled}.
Just as the Schmidt decomposition expresses a bipartite quantum state as a sum of tensor products of local states, where the number of terms (the Schmidt rank) defines the amount of entanglement between the two systems, Equation~\ref{eq:punc_sort_of_schmidt_decomposition} expresses the communication matrix as a sum of rank-1 outer products of local functions over $\xvars$ and $\yvars$.
By decomposing the matrix in this way, we are effectively isolating the \say{entanglement} (or communication complexity) across the variable partitioning of the circuit.

\begin{restatable}[\sdpunc Lower Bound]{lemma}{lemmawcblowerbound}
    \label{lemma:pcbs_lower_bound}
    Let \(\{C_n\}_{n \geq 1}\) be a family of \sdpuncs such that
    \(C_n\) represents \(\pcbsn\).
    Then
    \begin{align}
        |C_n| = 2^{\Omega(n)}.
        \tag*{\qedhere}
    \end{align}
    
\end{restatable}

\begin{proof}[Proof Sketch]
    We prove this result by bounding the rank of the communication matrix of \cbsn{}, following a strategy employed in \citep{fortune1978complexity,bova2016knowledge,pipatsrisawat2010lower}.
    We show that every vtree contains a node inducing a balanced partition of the variables $X \cup Y$.
    By counting pairs of variables crossing this partition, we identify a shift value that yields exponentially many assignments inducing a diagonal submatrix of the communication matrix.
    By the monotonicity of the rank, we have that the rank of the communication matrix is at least that of this identity submatrix.
    Finally, since the communication matrix rank of $\pcbsn$ is exponential, we have that Theorem~\ref{thm:structured_lower_bound} yields
    an exponential circuit size lower bound.
\end{proof}

\begin{proofpointer}
    We provide the full proof in Appendix~\ref{app:proof:lemma:pcbs_lower_bound}.
\end{proofpointer}

\subsection{Concluding the Proof}

By collecting the results from Lemma~\ref{lemma:pcbs_upper_bound} and Lemma~\ref{lemma:pcbs_lower_bound} we can conclude that there is indeed a \dpunc family that can represent $\pcbsn$ efficiently and that any \sdpunc representation will incur an exponential blow-up.
Furthermore, as every \sdpunc is also a \dpunc we can conclude that there exists an exponential separation between the circuit classes.
This separation between $\dpuncs$ and $\sdpuncs$ resolves Conjecture 7.1 in \citep{zuidberg2025quantum}.

\paragraph{Related Proofs.}
Our demonstrations of exponential separations follow the strategy used to derive separations in monotone circuits \citep{pipatsrisawat2010lower,bova2016knowledge}.
First, we choose a witness function to upper bound representations of given family of circuits.
Then we establish a lower bound on any representation of the family of circuits we want to show to be less expressive.
In \citet{pipatsrisawat2010lower}, the authors derive their lower bound by directly analyzing circuit decompositions, as in Lemma~\ref{lemma:punc_decomposition}; while \citet{bova2016knowledge} develop an analogous argument via communication complexity \citep{Kushilevitz_Nisan_1996}.

\section{Incomparability of \sdpuncs and \dpcs}
\label{sec:incomparability}

The preceding separations show that monotonicity and structured decomposability impose incomparable restrictions on circuit succinctness.
On some function families, non-monotone computation compensates for the restrictions imposed by structured decomposability; on others, the flexibility of unstructured decompositions outweighs the benefits of non-monotonicity.
Hence, neither \sdpuncs nor \dpcs uniformly provide the more succinct representation language.

\begin{restatable}[\sdpuncs and \dpcs Incomparability]{corollary}{clrsdpuncpcincomparability}
    \label{clr:sdpunc_pc_incomparability}
    There exists a family of functions admitting poly-size \sdpunc representations but requiring exponential-size \dpc representations.
    Conversely, there exists a family of functions admitting poly-size \dpc representations but requiring exponential-size \sdpunc representations.
    Hence,
    \begin{align*}
        \sdpunc \nleq \dpc
        \quad\text{and}\quad
        \dpc \nleq \sdpunc.
        \tag*{\qedhere}
    \end{align*}
\end{restatable}

\begin{proofpointer}
    This result is obtained by using witness functions $\udisjgn$ and $\cbsn$, respectively, for which \dpcs and \sdpuncs are intractable (Theorem~\ref{thm:decomposable_separation} and Lemma~\ref{lemma:pcbs_lower_bound}).
    We give the full proof in Appendix~\ref{app:proof:clr:sdpunc_pc_incomparability}.
\end{proofpointer}

This incomparability shows that monotonicity and structured decomposability impose fundamentally different restrictions on succinctness.
Neither restriction uniformly dominates the other:
for some function families, non-monotone computation compensates for the limitations of structured decomposability, whereas for others, the flexibility of unstructured decompositions is more valuable than non-monotonicity.

\section{Conclusions}

We have demonstrated that positive unital circuits act as a powerful and unifying framework for tractable probabilistic inference.
By moving beyond the scalar-valued computations of traditional probabilistic circuits and embracing a quantum-information-theoretic formalism, \puncs are the first class of probabilistic circuits to seamlessly encompass both well-known (decomposable) monotone probabilistic circuits and recently proposed (structured decomposable) non-monotone architectures.
This fills a crucial gap in the theoretical landscape of tractable probabilistic models, especially non-monotone ones, which have remained underexplored.

Concretely, the paper gives the first systematic succinctness map connecting monotone \pcs and \puncs via the exponential separations shown in Theorem~\ref{thm:structured_separation}, Theorem~\ref{thm:structured_punc_separation}, and Theorem~\ref{thm:decomposable_separation}.
The incomparability result in Corollary~\ref{clr:sdpunc_pc_incomparability}, establishes that monotonicity and structured decomposability are two orthogonal circuit properties.

By clarifying these relationships, our work updates the succinctness map for probabilistic circuits.
A key avenue for future research is to construct a comprehensive non-monotone succinctness map.
While previous works have systematically mapped classical arithmetic and tensor-based circuits across various structural constraints and query languages \citep{darwiche2002knowledge,glasser2019expressive,de2021compilation, quist2026tensor,vinkhuijzen2026knowledge}, a rigorous analog for matrix-valued computation remains to be built.
Developing this map will require translating classical properties, such as determinism, into the \punc framework to fully understand their impact on both expressivity and exact inference \citep{loconte2026square, exenbergerdeep}.

Furthermore, our result on lower-bounding the number of v-nodes by the matrix rank of the communication matrix and the newly introduced notion of v-node operator space dimension ($\osdim$) in Theorem~\ref{thm:structured_lower_bound} is of interest in its own right:
it establishes a principled tool for investigating non-monotone (multi-linear) circuit architectures.

Beyond structural constraints, our matrix-theoretic perspective opens several broader theoretical avenues.
Since exact probabilistic inference can quickly become a computational bottleneck, investigating hardness results and approximation bounds for non-monotone models constitutes an interesting direction \citep{leland2026hardness} for future work.
Moreover, while \puncs currently rely on multi-linear commputations, exploring their connections to non-multi-linear tractable models \citep{broadrick2025limits} could unlock even greater representational efficiency.

\section*{Acknowledgments}

The research was supported by the Wallenberg AI, Autonomous Systems and Software Program (WASP) funded by the Knut and Alice Wallenberg Foundation, and the Swedish Research Council (Vetenskapsrådet) through a Starting Grant (grant number 2025-06142).
The authors would like to thank Ondřej Kuželka and Antonio Vergari for insightful discussions.
The authors would also like to thank the anonymous reviewers for their invaluable comments.

\bibliography{arxiv_references}

\clearpage

\appendix

\section{Normalization Constant for $\udisjgn$}
\label{app:norm_const_UDISJ}

Let $G=(V,E)$ be a fixed simple undirected graph, and let
$n\coloneqq |V|$ and $m\coloneqq |E|$. Every assignment
$\xvars\in\boolset^{V}$ corresponds bijectively to the vertex
subset
\begin{align*}
    S_{\xvars}
    \coloneqq
    \{v\in V : \xvar_v=1\}.
\end{align*}

For each $S\subseteq V$, define the number of edges of $G$ induced
by $S$ as
\begin{align*}
    e_G(S)
    \coloneqq
    |E(G[S])|
    =
    \sum_{\{u,v\}\in E}
    \mathbf{1}\!\left[\{u,v\}\subseteq S\right].
\end{align*}
Therefore, the normalization constant can be written as
\begin{align}
    Z_\udisjgn
    &=
    \sum_{\xvars\in\boolset^V}
    \left(
        1-\sum_{\{u,v\}\in E}\xvar_u\xvar_v
    \right)^2
    \nonumber\\
    &=
    \sum_{S\subseteq V}
    \left(
        1-\sum_{\{u,v\}\in E}
        \mathbf{1}\!\left[\{u,v\}\subseteq S\right]
    \right)^2
    \nonumber\\
    &=
    \sum_{S\subseteq V}
    \left(1-e_G(S)\right)^2
    \nonumber\\
    &=
    2^n
    -2\sum_{S\subseteq V}e_G(S)
    +\sum_{S\subseteq V}e_G(S)^2.
    \label{eq:udisj-normalization-expansion}
\end{align}

We compute the first and second power sums of $e_G(S)$ separately.
For each edge $e\in E$, define
\begin{align*}
    I_e(S)
    \coloneqq
    \mathbf{1}[e\subseteq S].
\end{align*}
Consider an edge $e=\{u,v\}\in E$. An assignment $\xvars$ selects
both endpoints of $e$ if and only if
$\xvar_u=\xvar_v=1$. After fixing these two variables, the remaining
$n-2$ variables can be assigned arbitrarily. Hence, exactly
$2^{n-2}$ vertex subsets contain both endpoints of $e$. It follows
that
\begin{align}
    \sum_{S\subseteq V}e_G(S)
    &=
    \sum_{e\in E}
    \sum_{S\subseteq V}I_e(S)
    =
    m2^{n-2}.
    \label{eq:udisj-first-moment}
\end{align}

To compute the second power sum, we first expand the square:
\begin{align}
    e_G(S)^2
    &=
    \left(\sum_{e\in E}I_e(S)\right)^2
    \nonumber\\
    &=
    \sum_{e\in E}I_e(S)
    +
    2\sum_{\{e,f\}\in\binom{E}{2}}
    I_e(S)I_f(S),
    \label{eq:udisj-edge-square}
\end{align}
where we used the fact that $I_e(S)^2=I_e(S)$, since $I_e(S)\in\boolset$.

For each vertex $v\in V$, let
\begin{align*}
    \deg_G(v)
    \coloneqq
    \left|
        \left\{
            e\in E : v\in e
        \right\}
    \right|
\end{align*}
denote the degree of $v$ in $G$, that is, the number of edges
incident to $v$. Now, define
\begin{align*}
    A
    &\coloneqq
    \sum_{v\in V}
    \binom{\deg_G(v)}{2},
    &
    B
    &\coloneqq
    \binom{m}{2}-A.
\end{align*}

Consider a vertex $v\in V$. There are $\deg_G(v)$ edges incident
to $v$, and thus
\(
    \binom{\deg_G(v)}{2}
\)
ways to choose two distinct edges that meet at $v$. Summing this
quantity over all vertices counts every unordered pair of edges
sharing an endpoint. Moreover, because $G$ is simple, two distinct
edges cannot share both endpoints, and hence no such pair is counted
more than once. Therefore,
\(
    A=\sum_{v\in V}\binom{\deg_G(v)}{2}
\)
is precisely the number of unordered pairs of edges that share an
endpoint. Since there are $\binom{m}{2}$ unordered pairs of distinct
edges in total, the remaining
\(
    B=\binom{m}{2}-A
\)
pairs share no endpoints and are therefore vertex-disjoint.

If two edges share an endpoint, their union contains three vertices,
and hence exactly $2^{n-3}$ subsets contain both edges. If they are
vertex-disjoint, their union contains four vertices, and exactly
$2^{n-4}$ subsets contain both edges. Summing
Equation~\eqref{eq:udisj-edge-square} over all $S\subseteq V$ therefore
gives
\begin{align}
    \sum_{S\subseteq V}e_G(S)^2
    &=
    m2^{n-2}
    +2A2^{n-3}
    +2B2^{n-4}.
    \label{eq:udisj-second-moment}
\end{align}

Substituting Equations~\eqref{eq:udisj-first-moment}
and~\eqref{eq:udisj-second-moment} into
Equation~\eqref{eq:udisj-normalization-expansion}, we obtain
\begin{align*}
    Z_\udisjgn
    &=
    2^n
    -2m2^{n-2}
    +m2^{n-2}
    +2A2^{n-3}
    +2B2^{n-4}
    \nonumber\\
    &=
    2^n
    +(A-m)2^{n-2}
    +B2^{n-3}
    \nonumber\\
    &=
    2^n
    \left(
        1+\frac{A-m}{4}+\frac{B}{8}
    \right).
\end{align*}

Thus, $Z_\udisjgn$ can be computed directly from the number of edges
and the vertex degrees of $G$, since
\[
    A=\sum_{v\in V}\binom{\deg_G(v)}{2}
    \qquad\text{and}\qquad
    B=\binom{m}{2}-A.
\]
In particular, these quantities can be computed in time linear in
the size of an adjacency-list representation of $G$. Moreover,
$Z_\udisjgn>0$, since the empty vertex subset has no induced edges
and therefore contributes $1$ to the normalization constant.

\section{Proofs for Sections~\ref{sec:structured_separation}, \ref{sec:nonmonotonicity} and \ref{sec:incomparability}}

This section details the complete proofs for the theoretical results presented in Sections~\ref{sec:structured_separation}, \ref{sec:nonmonotonicity} and \ref{sec:incomparability}. We first prove the separation between structured decomposable circuits; then we establish the structural flattening of PUnCs via induced trees and v-nodes; and subsequently use these decompositions to prove the exponential rank lower bound for structured representations.

\subsection{Proof of Theorem~\ref{thm:structured_separation}}
\label{sec:proof:thm:structured_separation}

\thmstructuredseparation*

\begin{proof}
    First, since \dpcs and \diagpuncs are isomorphic  by \citep[Proposition~4.10]{zuidberg2025quantum}, we have that the same relation holds after imposing structured decomposability. Thus, every \sdpc can be represented as a \diagsdpunc, and therefore as an \sdpunc, with at most polynomial overhead.
    This proves the inclusion
    \begin{align}
        \nonumber
        \sdpc \leq \sdpunc .
    \end{align}

    It remains to be shown that the converse simulation does not hold:
    \citet[Theorem~1]{loconte2024subtractive} use the family $\udisjgn$ that admits poly-size squared non-monotone circuit representations, whereas every \sdpc representation of the same family has exponential size.
    
    Squared non-monotone circuits are a special case of a broader class of non-monotonic circuits, called Sum of Compatible Squares (\socss) \citep[Section~4]{loconte2025sum}, that can be described as

    \begin{align*}
        c(\mathbf{x}) = \sum_{i=1}^{R} c_i(\mathbf{x})^2,
    \end{align*}

    where $c_1,\ldots,c_R$ are smooth, structured-decomposable (possibly non-monotone) circuits respecting the same vtree. Squared non-monotone circuits are recovered by setting $R=1$.
    
    Moreover, \socss can be represented as \sdpuncs by combining \citet[Proposition~4.3]{zuidberg2025quantum} with \citet[Proposition~2]{loconte2025sum}.
    Hence, the function family identified by \citet{loconte2024subtractive} admits poly-size \sdpunc representations but requires exponential-size \sdpc representations. Therefore,
    \begin{align}
        \sdpunc \nleq \sdpc.
        \tag*{\qedhere}
    \end{align}
\end{proof}

Theorem~\ref{thm:structured_separation} places \sdpuncs within a broader pattern of structured non-monotone formalisms that subsume both monotone and squared representations.
The argument follows the same containment-plus-separation pattern used by \citet[Corollary~1]{wang2025relationship}: once a class efficiently represents both monotone and squared circuits, the known separation between these subclasses yields a strict succinctness advantage over either one individually.
A closely related perspective is implicit in the \msocss construction of \citet{loconte2025sum}, which contains both \sdpcs and \socss as special cases.
Our result establishes the analogous relationship within the \punc hierarchy.

\subsection{Proof of Lemma~\ref{lemma:punc_induced_tree}}
\label{sec:proof:lemma:punc_induced_tree}

\lemmapuncinducedtree*

\begin{proof}
    This proof follows via induction on the depth of the circuit. First, consider the base case ($\mathrm{depth} = 0$), \ie where the circuit consists of just a leaf. Then the induced tree is trivially correct, by choosing the identity map as transformation $\Phi$.

    Now, assume the induction hypothesis holds for circuits of depth at most $n$, and assume a circuit of depth $n+1$ where the root unit corresponds to a sum node. Then, we have that:

    \begin{align}
        \nonumber
        & f(\vvars) = O_{\mathrm{root}}(\vvars) = \sum_{i \in \inputs(\mathrm{root})} \weight_i \qop_i( O_i(\vvars_i)) \\
        \nonumber
        &= \sum_{i \in \inputs(\mathrm{root})} \weight_i \qop_i \left( \sum_{\itree\in\itreeset_i} \Psi_{\itree} \left[ \bigotimes_{ \ell\in\leaves(\itree)} O_\ell(\vvar_\ell) \right] \right) \\
        \nonumber
        &= \sum_{i \in \inputs(\mathrm{root})} \sum_{\itree\in\itreeset_i} \weight_i \qop_i \left( \Psi_{\itree} \left[ \bigotimes_{ \ell\in\leaves(\itree)} O_\ell(\vvar_\ell) \right] \right) \\
        \nonumber
        &= \sum_{i \in \inputs(\mathrm{root})} \sum_{\itree\in\itreeset_i} \varphi_{\itree} \left[ \bigotimes_{ \ell\in\leaves(\itree)} O_\ell(\vvar_\ell) \right] \\
        \nonumber 
        &= \sum_{\itree\in\itreeset} \varphi_{\itree} \left[ \bigotimes_{ \ell\in\leaves(\itree)} O_\ell(\vvar_\ell) \right]
    \end{align}
    where $\varphi_i$ is a linear transformation that represents the composition of $\qop \circ \Psi_{\itree}$ weighted by the scalar $\weight_i$.

    Conversely, if we have that the root of this depth $n+1$ circuit is a product node, we have:

    \begin{align}
        \nonumber
        & f(\vvars) = O_{\mathrm{root}}(\vvars) = \bigotimes_{i \in \inputs(\mathrm{root})} O_i(\vvars_i) \\
        \nonumber
        &= \bigotimes_{i \in \inputs(\mathrm{root})} \sum_{\itree\in\itreeset_i} \Psi_{\itree} \left[ \bigotimes_{ \ell\in\leaves(\itree)} O_\ell(\vvar_\ell) \right] \\
        \nonumber
        &= \sum_{\itree_i\in\itreeset_i} \sum_{\itree_j\in\itreeset_j} \bigotimes_{k \in \{i,j\}} \Psi_{\itree_k} \left[ \bigotimes_{ \ell\in\leaves(\itree_k)} O_\ell(\vvar_\ell) \right] \\
        \nonumber
        &= \sum_{\itree_i\in\itreeset_i, \itree_j\in\itreeset_j} (\Psi_{\itree_i} \otimes \Psi_{\itree_j}) 
        \left[ \bigotimes_{ \ell \in \leaves(\itree_i) \cup \leaves(\itree_j)} O_\ell(\vvar_\ell) \right] \\
        \nonumber
        &= \sum_{\itree\in\itreeset} \varphi_{\itree} \left[ \bigotimes_{ \ell\in\leaves(\itree)} O_\ell(\vvar_\ell) \right]
    \end{align}
    which follows by the decomposability property and linearity of the Kronecker product and using $\varphi_{\itree} = \Psi_{\itree_i} \otimes \Psi_{\itree_j}$.
\end{proof}

\subsection{Proof of Lemma~\ref{lemma:punc_decomposition}}
\label{sec:proof:lemma:punc_decomposition}

In order to prove Lemma~\ref{lemma:punc_decomposition}, we first show an important result relating v-nodes and induced trees, and then we split up the set of induced trees $\itreeset$ into smaller sets of induced trees, where we associate one set with each v-node.

\begin{restatable}[V-node in an Induced Tree]{lemma}{lemmavnodeitreeexistence}
    \label{lemma:vnode_itree}
    Let $\mathcal{C}$ be an \sdpunc respecting a vtree $T$ and let $\xvars_t = \vars(t)$ for some $t \in T$.
    Every induced tree $\itree$ of $\mathcal{C}$ contains a unique v-node $i$ with respect to $\xvars_t$ such that, for every node $u \in \itree$, we have that $u$ belongs to the subtree rooted at $i$ if and only if $\scope(u) \subseteq \xvars_t$.
\end{restatable}

\begin{proof}
    By construction, every sum unit in $\itree$ has exactly one input. Bypassing all sum units yields a tree $\jtree$ which, by structured decomposability, has the same structure as the vtree $T$. In particular, each node $t \in T$ has a unique corresponding node $u_t \in \jtree$ with $\scope(u_t) = \vars(t)$.
    Consequently, the nodes in $\jtree$ whose scopes are contained in $\xvars_t$ are precisely those in the subtree rooted at $u_t$.

    By smoothness, every bypassed sum unit has the same scope as its input. Let $i$ be the highest node on the path from $u_t$ to the root of $\itree$ with scope $\xvars_t$. It follows that $\scope(u) \subseteq \xvars_t$ if and only if $u$ belongs to the subtree of $\itree$ rooted at $i$.

    In particular, every node strictly above $i$ on the path to the root has scope not contained in $\xvars_t$.
    Hence, $i$ is a v-node of $\mathcal{C}$ and the unique node satisfying the statement of the lemma.
\end{proof}

Fix a node $t \in T$ and let $\xvars_t = \vars(t)$.
By Lemma~\ref{lemma:vnode_itree}, each induced tree $\itree$ contains a unique v-node $i$ with respect to $\xvars_t$ such that the subtree rooted at $i$ contains precisely those nodes in $\itree$ whose scopes are
contained in $\xvars_t$.
For each $i \in \vnodes(\xvars_t)$, let $\itreeset_i$ denote the set of induced trees for which $i$ is this unique v-node.
Since every induced tree belongs to exactly one such set, the non-empty sets $\itreeset_i$ form a partition of the set of all induced trees $\itreeset$.

We can now decompose each induced tree $\itree \in \itreeset_i$ into two components:
\begin{itemize}
    \item the \emph{inner induced tree} $\itree^\downarrow$, which is the subtree of $\itree$ rooted at $i$; and
    \item the \emph{outer induced tree} $\itree^\uparrow$, which is obtained by removing all descendants of $i$ from $\itree$, thereby treating $i$ as a leaf.
\end{itemize}
We denote the corresponding sets of inner and outer induced trees by $\itreeset_i^\downarrow$ and $\itreeset_i^\uparrow$, respectively.

By Lemma~\ref{lemma:vnode_itree}, the inner and outer induced trees share no nodes other than $i$.
Since $i$ is treated as a leaf in the outer induced tree, the
choices of inputs at sum units in the two trees can be made independently.
Hence, any inner induced tree in $\itreeset_i^\downarrow$ can be combined with any outer induced tree in $\itreeset_i^\uparrow$ at $i$ to obtain an induced tree in $\itreeset_i$.
We thus have a one-to-one correspondence between $\itreeset_i$ and $\itreeset_i^\uparrow \times \itreeset_i^\downarrow$.
Moreover, whenever $\itreeset_i \neq \emptyset$, the set $\itreeset_i^\downarrow$ contains all induced trees of the subcircuit rooted at $i$, since any such induced tree can replace the subtree rooted at $i$ without affecting the outer induced tree or the
subtree property of Lemma~\ref{lemma:vnode_itree}.

This decomposition is illustrated in Figure~\ref{fig:induced_tree_factorization}.
The leaves of the inner induced tree correspond to the variables in $\xvars_t$, whereas the leaves of the outer induced tree, apart from $i$, correspond to the complementary variable set $\yvars_t := \vvars \setminus \xvars_t$.
In what follows, we let $\leaves(\itree^\uparrow)$ denote the leaves of the outer induced tree excluding $i$.

Having established this structural decomposition of induced trees, we can now separate the computations over $\xvars_t$ and $\yvars_t$, as formalized in the following lemma.

\begin{figure*}[t]
    \centering
    % Subfigure (a): Structured Decomposable Circuit
    \begin{minipage}[t]{0.38\textwidth}
        \centering
        \begin{tikzpicture}[
            scale=0.88, every node/.style={transform shape},
            cnode/.style={circle, draw=black, thick, fill=white, inner sep=0pt, minimum size=15pt, font=\small},
            leaf/.style={rectangle, draw=black, thick, fill=white, inner sep=2pt, minimum size=14pt, font=\small}
        ]
            % Level 3: Root
            \node[cnode] (s0) at (0, 3.2) {$+$};
            
            % Level 2: Products
            \node[cnode] (p1) at (-1.2, 2.2) {$\times$};
            \node[cnode] (p2) at (1.2, 2.2) {$\times$};
            
            % Level 1: Sums
            \node[cnode] (sx) at (-1.8, 1.2) {$+$};
            \node[cnode] (sy) at (-0.6, 1.2) {$+$};
            \node[cnode] (sx2) at (0.6, 1.2) {$+$};
            \node[cnode] (sy2) at (1.8, 1.2) {$+$};
            
            % Level 0.5: Sub-products
            \node[cnode] (px1) at (-2.1, 0.2) {$\times$};
            \node[cnode] (px2) at (-1.5, 0.2) {$\times$};
            \node[cnode] (py1) at (-0.6, 0.2) {$\times$};
            \node[cnode] (px3) at (0.6, 0.2) {$\times$};
            \node[cnode] (py2) at (1.8, 0.2) {$\times$};
            
            % Level 0: Leaves
            \node[leaf] (x1) at (-2.2, -0.8) {$x_1$};
            \node[leaf] (x2) at (-1.4, -0.8) {$x_2$};
            \node[leaf] (x3) at (0.6, -0.8) {$x_3$};
            \node[leaf] (x4) at (1.8, -0.8) {$x_4$};

            % Edges
            \draw[thick] (s0) -- (p1); \draw[thick] (s0) -- (p2);
            \draw[thick] (p1) -- (sx); \draw[thick] (p1) -- (sy);
            \draw[thick] (p2) -- (sx2); \draw[thick] (p2) -- (sy2);
            
            \draw[thick] (sx) -- (px1); \draw[thick] (sx) -- (px2);
            \draw[thick] (sy) -- (py1);
            \draw[thick] (sx2) -- (px3);
            \draw[thick] (sy2) -- (py2);
            
            \draw[thick] (px1) -- (x1); \draw[thick] (px1) -- (x2);
            \draw[thick] (px2) -- (x1); \draw[thick] (px2) -- (x2);
            \draw[thick] (py1) -- (x3); \draw[thick] (py1) -- (x4);
            \draw[thick] (px3) -- (x1); \draw[thick] (px3) -- (x2);
            \draw[thick] (py2) -- (x3); \draw[thick] (py2) -- (x4);
        \end{tikzpicture}
        \caption*{(a) \sdpunc $\mathcal{C}$}
    \end{minipage}%
    \hfill
    % Subfigure (b): Vtree
    \begin{minipage}[t]{0.20\textwidth}
        \centering
        \makebox[\linewidth][c]{
        \begin{tikzpicture}[
            scale=0.88, every node/.style={transform shape},
            vdot/.style={circle, draw=black, fill=black, inner sep=0pt, minimum size=5pt},
            vleaf/.style={inner sep=1pt}
        ]
            \node[vdot, label=above:{$\{x_1,x_2,x_3,x_4\}$}] (vroot) at (0, 2.8) {};
            \node[vdot, label=left:{$v_x = \{x_1,x_2\}$}] (vx) at (-0.8, 1.6) {};
            \node[vdot, label=right:{$v_y = \{x_3,x_4\}$}] (vy) at (0.8, 1.6) {};
            
            \node[vdot] (lx1) at (-1.2, 0.4) {};
            \node[vdot] (lx2) at (-0.4, 0.4) {};
            \node[vdot] (lx3) at (0.4, 0.4) {};
            \node[vdot] (lx4) at (1.2, 0.4) {};
            
            \node[vleaf, below=0.05cm of lx1] {$x_1$};
            \node[vleaf, below=0.05cm of lx2] {$x_2$};
            \node[vleaf, below=0.05cm of lx3] {$x_3$};
            \node[vleaf, below=0.05cm of lx4] {$x_4$};
            
            \draw[thick] (vroot) -- (vx);
            \draw[thick] (vroot) -- (vy);
            \draw[thick] (vx) -- (lx1);
            \draw[thick] (vx) -- (lx2);
            \draw[thick] (vy) -- (lx3);
            \draw[thick] (vy) -- (lx4);
        \end{tikzpicture}
        }
        \caption*{(b) Vtree $V$}
    \end{minipage}%
    \hfill
    % Subfigure (c): Induced Tree Factorization
    \begin{minipage}[t]{0.38\textwidth}
        \centering
        \begin{tikzpicture}[
            scale=0.88, every node/.style={transform shape},
            % Outer tree style (Orange)
            outerN/.style={circle, draw=oiOrange, fill=oiOrange!20, line width=1.1pt, inner sep=0pt, minimum size=15pt, font=\small, text=oiOrange!80!black},
            outerL/.style={rectangle, draw=oiOrange, fill=oiOrange!20, line width=1.1pt, inner sep=2pt, minimum size=14pt, font=\small, text=oiOrange!80!black},
            % V-node style (Green)
            vNode/.style={circle, draw=oiGreen, fill=oiGreen!25, line width=1.4pt, inner sep=0pt, minimum size=16pt, font=\small\bfseries, text=oiGreen!50!black},
            % Inner tree style (SkyBlue)
            innerN/.style={circle, draw=oiSkyBlue, fill=oiSkyBlue!20, line width=1.1pt, inner sep=0pt, minimum size=15pt, font=\small, text=oiSkyBlue!80!black},
            innerL/.style={rectangle, draw=oiSkyBlue, fill=oiSkyBlue!20, line width=1.1pt, inner sep=2pt, minimum size=14pt, font=\small, text=oiSkyBlue!80!black},
            % Inactive style (Gray)
            inactN/.style={circle, draw=oiGray, fill=oiGray!10, thick, inner sep=0pt, minimum size=15pt, font=\small, text=oiGray},
            inactL/.style={rectangle, draw=oiGray, fill=oiGray!10, thick, inner sep=2pt, minimum size=14pt, font=\small, text=oiGray}
        ]
            % Level 3: Root
            \node[outerN] (s0) at (0, 3.2) {$+$};
            
            % Level 2: Products
            \node[outerN] (p1) at (-1.2, 2.2) {$\times$};
            \node[inactN] (p2) at (1.2, 2.2) {$\times$};
            
            % Level 1: Sums
            \node[vNode] (sx) at (-1.8, 1.2) {$i$};
            \node[outerN] (sy) at (-0.6, 1.2) {$+$};
            \node[inactN] (sx2) at (0.6, 1.2) {$+$};
            \node[inactN] (sy2) at (1.8, 1.2) {$+$};
            
            % Level 0.5: Sub-products
            \node[innerN] (px1) at (-2.1, 0.2) {$\times$};
            \node[inactN] (px2) at (-1.5, 0.2) {$\times$};
            \node[outerN] (py1) at (-0.6, 0.2) {$\times$};
            \node[inactN] (px3) at (0.6, 0.2) {$\times$};
            \node[inactN] (py2) at (1.8, 0.2) {$\times$};
            
            % Level 0: Leaves
            \node[innerL] (x1) at (-2.2, -0.8) {$x_1$};
            \node[innerL] (x2) at (-1.4, -0.8) {$x_2$};
            \node[outerL] (x3) at (0.6, -0.8) {$x_3$};
            \node[outerL] (x4) at (1.8, -0.8) {$x_4$};

            % Outer Tree Edges (Orange)
            \draw[line width=1.2pt, oiOrange] (s0) -- (p1);
            \draw[line width=1.2pt, oiOrange] (p1) -- (sy);
            \draw[line width=1.2pt, oiOrange] (p1) -- (sx);
            \draw[line width=1.2pt, oiOrange] (sy) -- (py1);
            \draw[line width=1.2pt, oiOrange] (py1) -- (x3);
            \draw[line width=1.2pt, oiOrange] (py1) -- (x4);

            % Inner Tree Edges (SkyBlue)
            \draw[line width=1.2pt, oiSkyBlue] (sx) -- (px1);
            \draw[line width=1.2pt, oiSkyBlue] (px1) -- (x1);
            \draw[line width=1.2pt, oiSkyBlue] (px1) -- (x2);

            % Inactive Edges (Gray, dashed)
            \draw[line width=0.8pt, oiGray, dashed] (s0) -- (p2);
            \draw[line width=0.8pt, oiGray, dashed] (p2) -- (sx2);
            \draw[line width=0.8pt, oiGray, dashed] (p2) -- (sy2);
            \draw[line width=0.8pt, oiGray, dashed] (sx) -- (px2);
            \draw[line width=0.8pt, oiGray, dashed] (sx2) -- (px3);
            \draw[line width=0.8pt, oiGray, dashed] (sy2) -- (py2);
            \draw[line width=0.8pt, oiGray, dashed] (px2) -- (x1);
            \draw[line width=0.8pt, oiGray, dashed] (px2) -- (x2);
            \draw[line width=0.8pt, oiGray, dashed] (px3) -- (x1);
            \draw[line width=0.8pt, oiGray, dashed] (px3) -- (x2);
            \draw[line width=0.8pt, oiGray, dashed] (py2) -- (x3);
            \draw[line width=0.8pt, oiGray, dashed] (py2) -- (x4);
        \end{tikzpicture}
        \caption*{(c) Induced Tree $\itree = \itree^\uparrow \cup \itree^\downarrow$}
    \end{minipage}
    \caption{Factorization of an induced tree $\itree \in \itreeset_i$ for $\xvars = \{x_1, x_2\}$ and $\yvars = \{x_3, x_4\}$. \textbf{(a)} A traditional structured decomposable circuit $\mathcal{C}$. \textbf{(b)} The vtree respected by $\mathcal{C}$, where $v_x$ is the vtree node corresponding to scope $\xvars$. \textbf{(c)} An induced tree $\itree$ characterized by v-node $i$ (\textbf{\textcolor{oiGreen}{green}}). Unselected branches are deactivated (\textbf{\textcolor{oiGray}{gray, dashed}}). The outer induced tree $\itree^\uparrow$ (\textbf{\textcolor{oiOrange}{orange}}) treats $i$ as a leaf and connects to $\yvars$-leaves. The inner induced tree $\itree^\downarrow$ (\textbf{\textcolor{oiSkyBlue}{blue}}) captures the selected subcircuit rooted at $i$ spanning $\xvars$-leaves.}
    \label{fig:induced_tree_factorization}
\end{figure*}

\begin{restatable}[Decomposition over Outer Induced Trees]
    {lemma}{lemmaitreesetxdecomposition}
    \label{lemma:itreeset_xdecomposition}
    Let $\mathcal{C}$ be an \sdpunc respecting a vtree $T$ over variables $\vvars$.
    For a node $t \in T$, let $\xvars_t = \vars(t)$ and $\yvars_t = \vvars \setminus \xvars_t$.
    Then the root operator can be decomposed as
    \begin{align}
        &\phantom{{}={}}O_{\mathrm{root}}(\vvars)
        \\
        &=
        \sum_{i \in \vnodes(\xvars_t)}
        \sum_{\itree^\uparrow \in \itreeset_i^\uparrow}
        \Psi_{\itree^\uparrow}
        \left(
            O_i(\xvars_t) \otimes
            \bigotimes_{l \in \leaves(\itree^\uparrow)}
            O_l(\yvars_l)
        \right),
        \nonumber
    \end{align}
    where $\Psi_{\itree^\uparrow}$ is the linear map
    induced by the computation units and edges in
    the outer induced tree $\itree^\uparrow$, treating
    $i$ as a leaf unit.
\end{restatable}

\begin{proof}
    By Lemma~\ref{lemma:punc_induced_tree}, the root operator can be written as a sum over all induced trees $\itree \in \itreeset$. Since the sets $\itreeset_i$ partition $\itreeset$, and each induced tree in $\itreeset_i$ can be decomposed into an inner and an outer induced tree, we obtain
    \begin{align}
        &\phantom{{}={}}O_{\mathrm{root}}(\vvars)
        \label{eq:lemma:decomp_over_out_step}
        \\
        &=
        \sum_{i \in \vnodes(\xvars_t)}
        \sum_{\itree^\uparrow \in \itreeset_i^\uparrow}
        {\color{oiBlue}\sum_{\itree^\downarrow \in \itreeset_i^\downarrow}}
        \Psi_{\itree^\uparrow}
        \Bigg[
        \nonumber
        \\
        &
        \qquad
            \Psi_{\itree^\downarrow}
            \left(
            {\color{oiBlue}
                \bigotimes_{k \in \leaves(\itree^\downarrow)}
                O_k(\xvars_k)
            }
            \right)
            \otimes
            \bigotimes_{l \in \leaves(\itree^\uparrow)}
            O_l(\yvars_l)
        \Bigg].
        \nonumber
    \end{align}
    By linearity of $\Psi_{\itree^\uparrow}$ and the tensor product in its first argument, we can move the summation over the inner induced trees inside the map $\Psi_{\itree^\uparrow}$ and obtain:
    {\color{oiBlue}
    \begin{align*}
        \sum_{\itree^\downarrow \in \itreeset_i^\downarrow}
        \Psi_{\itree^\downarrow}
        \left(
            \bigotimes_{k \in \leaves(\itree^\downarrow)}
            O_k(\xvars_k)
        \right).
    \end{align*}
    }
    By Lemma~\ref{lemma:punc_induced_tree}, we can identify this sum with $O_i(\xvars_t)$ and substituting this expression into Equation~\ref{eq:lemma:decomp_over_out_step} yields the desired result.
\end{proof}

\lemmastructuredpuncdecomposition*

\begin{proof}
    Consider the induced tree decomposition from Lemma~\ref{lemma:itreeset_xdecomposition}. For each v-node $i \in \vnodes(\xvars)$, we can define the following map for its operator $O_i(\xvars)$:
    \begin{align*}
        \mathcal{E}_{i,\yvars}[ O_i(\xvars) ] \coloneqq \sum_{\itree^\uparrow \in \itreeset_i^\uparrow} \Psi_{\itree^\uparrow} \left( O_i(\xvars) \otimes \bigotimes_{l \in \leaves(\itree^\uparrow)} O_l(\yvars_l) \right).
    \end{align*}
    By the linearity of the quantum maps $\Psi_{\itree^\uparrow}$ and of the Kronecker product, we have that $\mathcal{E}_{i,\yvars}$ is a linear map acting on $O_i(\xvars)$, parameterized entirely by $\yvars$ variables.

    Substituting $\mathcal{E}_{i,\yvars}[O_i(\xvars)]$ into the expression from Lemma~\ref{lemma:itreeset_xdecomposition} yields the desired equation:
    \begin{align*}
        O_{\Root}(\vvars) = \sum_{i \in \vnodes(\xvars)} \mathcal{E}_{i,\yvars} \left[ O_i(\xvars) \right].
    \end{align*}
\end{proof}

\subsection{Proof of Theorem~\ref{thm:structured_lower_bound}}
\label{sec:proof:thm:structured_lower_bound}

\thmstructuredlowerbound*

\begin{proof}
    By applying the decomposition from Lemma~\ref{lemma:punc_decomposition}, the probability computed by the root  becomes

    \begin{equation}
        \nonumber
        \comatrix_{f}^{\Xvars \mid \Yvars}(\xvars, \yvars) = \sum_{i \in \vnodes(\xvars)} \Trace\Big[ \mathcal{E}_{i,\yvars}[O_i(\xvars)] \rho \Big].
    \end{equation}

    First, note that the $\yvars$-dependent superoperator $\mathcal{E}_{i,\yvars}$ is a completely positive linear map acting on the space of complex matrices. Since this space is equipped with the trace as an inner product, $\langle A, B \rangle = \operatorname{Tr}[A^* B]$, which defines the Frobenius inner product \citep{watrous2018theory}, we have that $\mathcal{E}_{i,\yvars}$ possesses a unique adjoint map $\mathcal{E}_{i,\yvars}^\dagger$ \citep{nielsen2010quantum}. By definition, the adjoint of a linear operator satisfies $\langle \mathcal{E}_{i,\mathbf{y}}(A), B \rangle = \langle A, \mathcal{E}_{i,\mathbf{y}}^\dagger(B) \rangle$. This allows us to shift the $\yvars$-dependent superoperator off the $\xvars$-dependent operator and onto the constant root measurement operator $\rho$:

    \begin{equation}
        \nonumber
        \Trace\Big[ \mathcal{E}_{i,\yvars}[O_i(\xvars)] \rho \Big] = \Trace\Big[ O_i(\xvars) \mathcal{E}_{i,\yvars}^\dagger[\rho] \Big]
    \end{equation}
        
    Since $\rho$ is a constant matrix and the adjoint map depends entirely on $\yvars$, the evaluation of this map yields a new matrix that depends exclusively on $\yvars$. By defining this new $\yvars$-dependent matrix as $W_i(\yvars) \equiv \mathcal{E}_{i,\yvars}^\dagger[\rho]$, the entire upper circuit collapses into a local trace at the v-node:

    \begin{equation}
        \nonumber
        \comatrix_{f}^{\Xvars \mid \Yvars}(\xvars, \yvars) = \sum_{i \in \vnodes(\xvars)} \Trace\Big[ O_i(\xvars) W_i(\yvars) \Big]
    \end{equation}
        
    Now, note that each v-node operator $O_i(\xvars)$ is an element residing in the (finite) vector space $\mathcal L (\mathcal G_i)$. Hence, we can rewrite each v-node operator $O_i$ with a fixed basis $\{E_k\}_{k=1}^{\dim (\mathcal L (\mathcal G_i))}$ for this matrix space. We then expand $O_i(\xvars)$ into scalar coefficients $a_{i,k}(\xvars)$ dependent strictly on $\xvars$:

    \begin{equation}
        \label{eq:operator_decomposition}
        \nonumber
        O_i(x) = \sum_{k=1}^{\dim (\mathcal L (\mathcal G_i))} a_{i,k}(x) E_k
    \end{equation}
    
    Moreover, let the $\yvars$-dependent scalar trace term be defined as $b_{i,k}(\yvars) \equiv \Trace[ E_k W_i(\yvars) ]$. Then the equation factorizes perfectly into a sum of scalar products:

    \begin{equation}
        \nonumber
        \comatrix_{f}^{\Xvars \mid \Yvars}(\xvars, \yvars) = \sum_{i \in \vnodes(\xvars)} \! \sum_{k=1}^{\dim (\mathcal L (\mathcal G_i))} \! a_{i,k}(\xvars) b_{i,k}(\yvars)
    \end{equation}

    Now, note that $\dim (\mathcal L (\mathcal G_i))$ is by definition upper-bounded by $\osdim(\xvars)$, since $\osdim(\xvars)$ corresponds to the dimension size of the v-node operator that resides in the largest vector space. Thus, we can rewrite the previous equation by considering a larger vector space for every operator:

    \begin{equation}
        \nonumber
        \comatrix_{f}^{\Xvars \mid \Yvars}(\xvars, \yvars) = \sum_{i \in \vnodes(\xvars)} \! \sum_{k=1}^{\osdim(\xvars)} \! a_{i,k}(\xvars) b_{i,k}(\yvars)
    \end{equation}
    
    To bound the rank of the entire communication matrix $\comatrix_{f}^{\Xvars \mid \Yvars}$, we must transition from this local scalar evaluation to a global matrix representation. If we evaluate the scalar function $a_{i,k}(\xvars)$ over all $2^{|\Xvars|}$ possible assignments of $\xvars$, we generate a column vector $\alpha_{i,k}$. Similarly, evaluating $b_{i,k}(\yvars)$ over all $2^{|\Yvars|}$ possible assignments of $\yvars$ yields a row vector $\beta_{i,k}^\top$. 
    
    The scalar product $a_{i,k}(\xvars) b_{i,k}(\yvars)$ represents exactly the $(\xvars, \yvars)$-th entry of the outer product of these two vectors $\alpha$ and $\beta$. Therefore, we can express the full communication matrix $\comatrix_{f}^{\Xvars \mid \Yvars}$ algebraically as a sum of outer products:

    \begin{equation}
        \nonumber
        \comatrix_{f}^{\Xvars \mid \Yvars} = \sum_{i \in \vnodes(\xvars)} \sum_{k=1}^{\osdim(\xvars)} \alpha_{i,k} \beta_{i,k}^\top.
    \end{equation}
        
    By the subadditivity of matrix rank, the total rank of $\comatrix_{f}^{\Xvars \mid \Yvars}$ cannot exceed the number of rank-1 terms in the sum. There are at most $\osdim(\xvars)$ terms for each of the v-nodes. This yields an upper bound w.r.t. the matrix rank

    \begin{equation}
        \nonumber
        \Rank(\comatrix_{f}^{\Xvars \mid \Yvars}) \le |\vnodes(\xvars)| \cdot \osdim(\xvars)
    \end{equation}
    
    Isolating $|\vnodes(\xvars)|$, we arrive at the desired lower bound, the minimum number of v-nodes required to compute the target function:

    \begin{equation}
        \nonumber
        |\vnodes(\xvars)| \ge \frac{\Rank(\comatrix_{f}^{\Xvars \mid \Yvars})}{\osdim(\xvars)}
    \end{equation}
    
    This demonstrates that if a target function $f(\Vvars)$ has a communication matrix with rank $r$, any structured PUnC computing it must contain at least $\Omega(\nicefrac{r}{\osdim(\xvars)})$ v-nodes with respect to the partition $\{\xvars, \yvars\}$.
\end{proof}

\subsection{Proof of Lemma~\ref{lemma:pcbs_lower_bound}}
\label{app:proof:lemma:pcbs_lower_bound}

\lemmawcblowerbound*

\begin{proof}
    Fix \(n\), and let \(C_n\) be an arbitrary SD-PUnC representing \(\pcbsn\). Let \(T_n\) be a vtree respected by \(C_n\).

    By Theorem~\ref{thm:cbs_blownup_app}, there exists a balanced node \(t \in T_n\) such that, for
    \[
        \zvars := \vars(t)
        \qquad\text{and}\qquad
        \overline{\zvars} := \vvars \setminus \zvars,
    \]
    the communication matrix of \(\cbsn\) with respect to the partition \(\{\Zvars,\overline{\Zvars}\}\) has rank
    \[
        \Rank\!\left(
            \comatrix_{\cbsn}^{\Zvars \mid \overline{\Zvars}}
        \right)
        = 2^{\Omega(n)}.
    \]

    The communication matrix of the normalized distribution satisfies
    \[
        \comatrix_{\pcbsn}^{\Zvars \mid \overline{\Zvars}}
        =
        \frac{1}{Z_{\cbsn}}
        \comatrix_{\cbsn}^{\Zvars \mid \overline{\Zvars}}.
    \]
    Since \(Z_{\cbsn}=n2^n\) is non-zero, scalar multiplication does not change matrix rank. Hence,
    \[
        \Rank\!\left(
            \comatrix_{\pcbsn}^{\Zvars \mid \overline{\Zvars}}
        \right)
        =
        2^{\Omega(n)}.
    \]

    Applying Theorem~\ref{thm:structured_lower_bound} to \(C_n\) and the partition \(\{\Zvars,\overline{\Zvars}\}\) gives
    \[
        |\vnodes(\zvars)|
        \geq
        \frac{
            \Rank \left(
                \comatrix_{\pcbsn}^{\Zvars \mid \overline{\Zvars}}
            \right)
        }{
            \osdim(\zvars)
        }.
    \]

    Since we are concerned with tractable representations, we assume polynomial-dimensionality of both the Kraus operators and POVMs in the leaves, therefore, we have that \(\osdim(\zvars) \le n^{O(1)}\), i.e. the dimension of the operator space must be of polynomial size w.r.t. the number of input variables. Consequently,
    \[
        |\vnodes(\zvars)|
        \geq
        \frac{\Rank \left(
                \comatrix_{\pcbsn}^{\Zvars \mid \overline{\Zvars}}
            \right)}{n^{O(1)}}.
    \]

    By Theorem~\ref{thm:cbs_blownup_app}, we have that the rank of communication matrix representing $\pcbsn$ is exponential. Therefore, it follows that
    \[
        |\vnodes(\zvars)|
        \geq
        \frac{2^{\Omega(n)}}{n^{O(1)}}
        = 2^{\Omega(n)}.
    \]
    
    Finally, since every v-node is a computation unit of \(C_n\), we have the desired lower bound
    \[
        |C_n|
        \geq
        |\vnodes(\zvars)|
        \geq
        2^{\Omega(n)}.
    \]
\end{proof}

\subsection{Proof of Corollary~\ref{clr:sdpunc_pc_incomparability}}\label{app:proof:clr:sdpunc_pc_incomparability}

\clrsdpuncpcincomparability*

\begin{proof}
    We prove the two non-simulation directions using the function families introduced in Sections~\ref{sec:decomposability} and~\ref{sec:nonmonotonicity}.
    For the first direction, consider the normalized $\udisjgn$ distributions \(\{P_{G_n}\}_{n\geq 1}\) associated with the expander family used in Theorem~\ref{thm:decomposable_separation}.
    As shown in the proof of that theorem, these distributions admit poly-size \sdpunc representations, since the corresponding squared circuits can be simulated by \sdpuncs with at most polynomial overhead.
    On the other hand, every \dpc representation of \(P_{G_n}\) has size \(2^{\Omega(n)}\). 
    Therefore,
    \(
        \sdpunc \nleq \dpc.
    \)

    For the converse direction, consider the normalized circular bit-shift distributions \(\{\pcbsn\}_{n\geq 1}\).
    By Lemma~\ref{lemma:pcbs_upper_bound}, they admit polynomial-size \dpc representations as mixtures of (probabilistic) OBDDs.
    By Lemma~\ref{lemma:pcbs_lower_bound}, every \sdpunc representation of \(\pcbsn\) has size \(2^{\Omega(n)}\).
    Consequently,
    \(
        \dpc \nleq \sdpunc.
    \)
    The two circuit classes are therefore incomparable with respect to succinctness.
\end{proof}

\section{$\cbsn$ Blow-Up}
\label{app:cbs_blowup}

A fundamental property of vtrees (Definition~\ref{def:vtree}) is that they allow us to find a balanced node that roughly partitions the variables in two sets of equal size. Guaranteeing the existence of such a balanced node is crucial for establishing our lower bound.

\begin{lemma}[Balanced Node for Subsets]
    \label{lemma:balanced_node}
    Given a vtree $T$ over variables $\vvars$ and a target subset of variables $\zvars \subseteq \vvars$, there always exists a node $t$ in $T$ such that the number of leaves under $t$ belonging to $\zvars$ is strictly greater than $\frac{|\zvars|}{3}$ and at most $\frac{2|\zvars|}{3}$.
\end{lemma}

\begin{proof}
    Let $W(v)$ be a weight function for the nodes in $T$ corresponding to the number of leaves in the sub-tree rooted at $v$ that belong to $\zvars$. Starting at the root $r$ (where $W(r) = |\zvars|$), we iteratively move to the heavier child. We repeat this process until we reach a node $t$ where $W(t) \le \frac{2|\zvars|}{3}$. Because $t$ was the heavier child of its parent, it contains at least half of its parent's weight. Since its parent had a weight strictly greater than $\frac{2 \cdot |\zvars|}{3}$, the node $t$ must have a weight strictly greater than $\frac{|\zvars|}{3}$.
\end{proof}

The rank of this Communication Matrix directly characterizes the complexity of evaluating the function across the partition. We are now ready to state our main result: for the Circular Bit-Shift (CBS) function, the communication matrix associated with any balanced partition induced by a vtree inherently exhibits an exponential rank. Notice here that we are talking about the general, and not focused on the non-negative rank \citep{jukna2014boolean, yannakakis1991expressing}, which is usually the focus when one is considering the monotonic setting.

\theorem[CBS Blow-Up]{
    \label{thm:cbs_blownup_app}
    Consider the $\cbsn$ function over variables $\xvars$, $\yvars$, and $\svars$, each of cardinality $n$. Let $\vvars$ be the union of these variables, and let $T$ be a vtree over $\vvars$. Then the communication matrix of the $\cbsn$ function associated with the partition induced by a balanced node in $T$ has exponential matrix rank.
}

\proof{
    In the context of the $\cbsn$ function, we are primarily concerned with crossing pairs between $\xvars$ and $\yvars$; that is, variables from the $\Xvars$ set that are in one side of the partition form a crossing pair with $\Yvars$ variables that are in the other side of the partition, and vice-versa.

    By Lemma~\ref{lemma:balanced_node}, there is a balanced node $t$ in the vtree $T$ such that $\zvars = \vars(t)$ satisfies the following relationship regarding the subset $S$:
    
    \begin{equation}
        \frac{2n}{3} < |\zvars \cap (\xvars \cup \yvars)| \le \frac{4n}{3}
    \end{equation}

    The importance of a balanced node is that the number of $\xvars \cup \yvars$ variables inside (and outside) of $t$ grows linearly with the input size of the $\cbsn$ function.

    Since there may be shift variables ($\svars$) inside of $\zvars$, and we are mainly concerned with crossing pairs, we define $\wvars = \zvars \cap (\xvars \cup \yvars)$. Moreover, we define $\uvars$ as the complement of $\wvars$ with respect to $\xvars \cup \yvars$. Consequently, $\uvars$ forms a partition with $\wvars$ over the set $\xvars \cup \yvars$, creating the two sides of the crossing pairs.

    First, define $k = |\wvars|$. Next, employ the notation $\xvars_\wvars = \xvars \cap \wvars$ and $\yvars_\wvars = \yvars \cap \wvars$, and define similar notation for $\uvars$. The following relationships are immediate:
    
    \begin{align*}
        & |\xvars_\wvars| + |\yvars_\wvars| = |\wvars| \eqqcolon k \\
        & |\uvars| = |\xvars| + |\yvars| - |\wvars| = 2n - k \\
        & |\xvars_\wvars| + |\xvars_\uvars| = n = |\yvars_\wvars| + |\yvars_\uvars| \\
        & |\xvars \cup \yvars| = 2n = (|\xvars_\wvars| + |\yvars_\wvars|) + (|\xvars_\uvars| + |\yvars_\uvars|)
    \end{align*}

    Consequently, if we consider the bipartite graph of the partition $\{\Wvars, \Uvars\}$, where $\xvars$ variables on one side of the partition connect to $\yvars$ variables on the other (and vice-versa), we have that the total number of crossing pairs is given by:
    
    \begin{align*}
        &\phantom{{}={}} |\xvars_\wvars| \cdot |\yvars_\uvars| + |\yvars_\wvars| \cdot |\xvars_\uvars| \\
        &= |\xvars_\wvars| \cdot (n - |\yvars_\wvars|) + |\yvars_\wvars| \cdot (n - |\xvars_\wvars|) \\
        &= n|\xvars_\wvars| - |\xvars_\wvars| \cdot |\yvars_\wvars| + n|\yvars_\wvars| - |\yvars_\wvars| \cdot |\xvars_\wvars| \\
        &= n \cdot (|\xvars_\wvars| + |\yvars_\Wvars|) - 2 \cdot (|\xvars_\wvars| \cdot |\yvars_\wvars|) \\
        &= n \cdot k - 2 \cdot (|\xvars_\wvars| \cdot |\yvars_\wvars|)
    \end{align*}

    By the inequality of arithmetic and geometric mean (AM-GM), the number of Crossing Pairs is lower bounded by $n \cdot k - \frac{k^2}{2}$. This minimum occurs when both $\xvars_\wvars$ and $\yvars_\wvars$ have the same cardinality, $\frac{k}{2}$. Since $k$ belongs to the interval $2n/3 < k \le 4n/3$ and $nk - k^2/2$ is concave, the number of crossing pairs is at least $4n^2/9$.

    Because there are $n$ possible shift values, the Average Pigeonhole Principle guarantees there exists a specific shift value $s^*$ that satisfies at least $\frac{4n}{9}$ crossing pairs (\ie at least the mean). Since crossing pairs may be directed from $\xvars$ to $\yvars$ or $\yvars$ to $\xvars$, we assume without loss of generality that at least half of these edges go from $\xvars_\wvars$ to $\yvars_\uvars$. Hence, there is a set of indices $I$ of size $|I| \ge \frac{2n}{9}$ corresponding to these specific crossing pairs.

    We now construct a fooling set $\mathcal{F}$ of size $2^{|I|}$ to demonstrate the exponential rank blow-up. For each binary string in $\boolset^{|I|}$, we construct a complete assignment $\alpha$:
    
    \begin{enumerate}
        \item Set $x_i = y_{\langle i + s^* \rangle_n} = \alpha_i$ for $i \in I$.
        \item Set all other $\xvars$ and $\yvars$ variables to $0$.
        \item Set the shift variable for $s^*$ to $1$, and all other shift variables to $0$.
    \end{enumerate}

    Let $\comatrix_{\cbsn}^{\Wvars \mid \Uvars}$ be the communication matrix of $\cbsn$ across the partition $\{\Wvars, \Uvars\}$. The fooling set $\mathcal{F}$ provides a set of indices for a submatrix of $\comatrix_{\cbsn}^{\Wvars \mid \Uvars}$. For any assignment $\alpha$ derived from the fooling set, the CBS function is satisfied, so the diagonal entry is $\comatrix_{\cbsn}^{\Wvars \mid \Uvars}(\alpha_\Wvars, \alpha_\Uvars) = 1$.

    Now, consider two distinct assignments $\alpha$ and $\alpha'$ induced by distinct strings in the fooling set. A mixed assignment $\alpha_{\mathrm{mix}}$ takes the variables of $\wvars$ from $\alpha$ and the variables of $\uvars$ from $\alpha'$. Because $\alpha \neq \alpha'$, there exists an index $i \in I$ such that $x_i = \alpha_i$ (from $\Wvars$) but $y_{\langle i + s^* \rangle_n} = \alpha'_i$ (from $\Uvars$). Thus, $x_i \neq y_{\langle i + s^* \rangle_n}$, violating the CBS equality condition for shift $s^*$. Consequently, the CBS function evaluates to $0$, meaning the off-diagonal entry is $\comatrix_{\cbsn}^{\Wvars \mid \Uvars}(\alpha_\Wvars, \alpha'_\Uvars) = 0$.

    This demonstrates that the submatrix of $\comatrix_{\cbsn}^{\Wvars \mid \Uvars}$ restricted to $\mathcal{F} \times \mathcal{F}$ is an identity matrix of size $2^{|I|} \times 2^{|I|}$. Since the rank of a matrix is lower-bounded by the rank of any of its submatrices, the rank of $\comatrix_{\cbsn}^{\Wvars \mid \Uvars}$ is at least $2^{|I|} \ge 2^{\nicefrac{2n}{9}}$. Therefore, the communication matrix of the CBS function exhibits exponential rank under this partition.
}

\clearpage

\end{document}